\documentclass[11pt,a4paper]{article}

\usepackage[margin=2.5cm]{geometry}
\usepackage[T1]{fontenc}
\usepackage{lmodern}
\usepackage{amsmath,amssymb}
\usepackage{graphicx}
\usepackage{booktabs}
\usepackage[font=small,labelfont=bf]{caption}
\usepackage{authblk}
\usepackage[authoryear,round]{natbib}
\usepackage{microtype}
\usepackage{placeins}
\usepackage[hidelinks]{hyperref}
\newcommand{\doi}[1]{doi: \href{https://doi.org/#1}{\nolinkurl{#1}}}
\hypersetup{
    pdftitle={Breakdown of Tollmien-Schlichting waves in pulsatile channel flow},
    pdfauthor={Duosi Fan and Chiyu Xie}
}

\numberwithin{equation}{section}
\newcommand{\Rey}{\mbox{\textit{Re}}}
\newcommand{\Wom}{\mbox{\textit{Wo}}}
\newcommand{\bnabla}{\boldsymbol{\nabla}}

\title{Breakdown of Tollmien-Schlichting waves in pulsatile channel flow}
\author[1]{Duosi Fan}
\author[1,2,3]{Chiyu Xie}

\affil[1]{School of Astronautics, Beihang University, Beijing 100191, China}
\affil[2]{State Key Laboratory of High-Efficiency Reusable Aerospace Transportation Technology, Beijing,~102206,~China}
\affil[3]{Ningbo Institute of Technology, Beihang University, Ningbo, 315100, China}
\date{\small Corresponding author: Chiyu Xie, \href{mailto:xiechiyu@buaa.edu.cn}{xiechiyu@buaa.edu.cn}}

\begin{document}
\maketitle

\begin{abstract}
The breakdown of Tollmien--Schlichting (TS) waves in pulsatile channel flow is
investigated using Floquet analysis and two- and three-dimensional direct numerical
simulations at $\Rey=5000$ and $\Wom=10$. Increasing pulsation produces strong
intracyclic amplification of the primary TS wave while only weakly changing its
preferred streamwise wavelength. Two-dimensional simulations recover the cruising
and ballistic nonlinear regimes. An energy-budget analysis further shows that the
rapid energy oscillations in the cruising regime arise from repeated reversals of
production associated with rapid changes in the correlation between the streamwise
and wall-normal disturbance velocities, whereas ballistic decay is aided by a
temporary reversal of production. Three-dimensional simulations show that pulsation
changes not only the onset time of breakdown but also its intermediate organisation.
The steady case develops a strong streamwise-invariant response and prominent streaks
before rapid breakdown, while stronger pulsation preserves the amplified
two-dimensional wave over a larger fraction of the breakdown interval and
substantially weakens this streaky intermediate stage. Componentwise energy-transfer
analysis identifies the corresponding change in nonlinear pathway: the dominant
nonlinear input to the three-dimensional wave field is supplied by the streak in
steady and weakly pulsatile flow, but shifts to the two-dimensional wave at larger
pulsation amplitudes. Once established, the three-dimensional field extracts
substantial energy directly from the instantaneous mean shear and ultimately
dominates the Reynolds shear stress. Pulsation therefore reorganises the route from
a primary TS wave to broadband three-dimensional motion, rather than simply
accelerating the classical steady-flow transition sequence.
\end{abstract}

\section{Introduction}\label{sec:intro}
% background
Transition from laminar to turbulent flow can arise through fundamentally different
amplification mechanisms depending on the nature of the disturbances. In sufficiently
quiet environments, transition may follow an orderly route initiated by the exponential
amplification of modal instability waves. At higher disturbance levels, finite-amplitude
perturbations can bypass this orderly route through nonmodal transient
growth \citep{schmidStabilityTransitionShear2001,schmidNonmodalStabilityTheory2007,avilaTransitionTurbulencePipe}.
In steady wall-bounded shear flows, the orderly route associated with Tollmien--Schlichting
(TS) waves has been extensively studied \citep{zangNumericalExperimentsStability1989, kleiserNumericalSimulationTransition1991, sandhamLateStagesTransition1992}.
However, in many biological and engineering systems, wall-bounded flows are subject
to pulsatile variations in pressure gradient or flow rate \citep{kuBloodFlowArteries1997, zamirPhysicsPulsatileFlow2000}.
The resulting time variation in the shear of the laminar base flow can alter the
dynamics of transition. Despite this temporal modulation, the pulsatile base flow
can support a primary two-dimensional instability continuously connected to the
classical TS branch \citep{vonkerczekInstabilityOscillatoryPlane1982,pierLinearNonlinearDynamics2017,kernTransientLinearStability2021, kernSubharmonicEigenvalueOrbits2022}.
In this work, we investigate the orderly transition triggered by this primary
instability in pulsatile channel flow and compare it with the corresponding
transition in steady channel flow.

% review of TS breakdown in steady flow
In steady flow, the orderly route described above begins with the growth of a
two-dimensional TS wave, which can approach a saturated state at finite amplitude \citep{stuartNonlinearMechanicsHydrodynamic1958}.
The finite-amplitude wave is susceptible to secondary instability, which produces
characteristic three-dimensional $\Lambda$ vortices \citep{kozlovDevelopmentFiniteamplitudeDisturbances1984,zangNumericalExperimentsStability1989}.
Two canonical arrangements are commonly observed. In K-type, or fundamental,
instability, the $\Lambda$ vortices in successive rows are aligned in the streamwise
direction, whereas in H-type, or subharmonic, instability they form a staggered
pattern with twice the streamwise period of the primary TS wave \citep{klebanoffThreedimensionalNatureBoundarylayer1962, sandhamLateStagesTransition1992,herbertSecondaryInstabilityBoundary1988, ristDirectNumericalSimulation1995,sayadiDirectNumericalSimulation2013}.
The subsequent evolution involves ejections, sweeps, low- and high-speed streaks,
elevated shear layers and hairpin-like vortices, followed by progressively smaller
scales and turbulent breakdown \citep{sandhamLateStagesTransition1992,sayadiDirectNumericalSimulation2013, leeSimulationsNaturalTransition2017,picellaLaminarTurbulentTransition2019}.
The development of broadband three-dimensional motion can be quantified through
a modal decomposition of the disturbances. Spectral analysis of transition in steady
channel flow shows that streamwise-invariant modes associated with streaks in the
streamwise velocity grow strongly and play an important dynamical role during
secondary instability \citep{saikiSpatialSimulationSecondary1993,singerEffectsStreamwiseVortices1989}.
Streamwise vortices and streaks are also central elements of the self-sustaining
process of developed wall turbulence, with streak amplification arising through the
lift-up mechanism \citep{hamiltonRegenerationMechanismsNearwall1995, lozano-duranCauseandeffectLinearMechanisms2021}.
Analysis of intermodal energy transfer further reveals substantial redistribution
of energy among the mean, two-dimensional and three-dimensional modes, including
a net transfer from three-dimensional disturbances back to the two-dimensional wave
during the later stages of secondary instability \citep{orszagSecondaryInstabilityWallbounded1983, saikiSpatialSimulationSecondary1993}.

% review of LSA
The stability of pulsatile flow and its transition to turbulence depend on the Reynolds
number $\Rey$, the pulsation amplitude and the pulsation frequency. The frequency is
commonly characterised by the Womersley number $\Wom$ \citep{womersleyMethodCalculationVelocity1955}.
The modal stability of time-periodic flows has traditionally been studied using Floquet
theory \citep{groschStabilitySteadyTimedependent1968,vonkerczekInstabilityOscillatoryPlane1982,
rozhdestvenskiiInvestigationStabilityPulsating1989,thomasLinearStabilityOscillatory2011,
andrianoAsymptoticAnalysisPulsating2024}. Using the asymptotic modal growth rate over
successive periods, \citet{pierLinearNonlinearDynamics2017} showed that increasing the
pulsation amplitude is predominantly destabilising at lower Womersley numbers but
stabilising at higher Womersley numbers, with the strongest destabilisation near
$\Wom\simeq7$. Although this growth rate determines the net amplification of a mode
from cycle to cycle, considerably larger amplification can occur within a single
period. Such intracyclic growth was observed by \citet{singerNumericalSimulationsTransition1989}
and systematically quantified by \citet{pierLinearNonlinearDynamics2017}, who found
enormous variations in disturbance energy within a cycle, particularly at low
pulsation frequencies. The pronounced phase dependence of the instantaneous dynamics
was further characterised using optimally time-dependent modes, while analyses of
the evolving spectrum revealed exceptional points and subharmonic eigenvalue orbits
associated with changes in the dominant disturbance branches during the cycle
\citep{kernTransientLinearStability2021,kernSubharmonicEigenvalueOrbits2022}.
Large intracyclic amplification also occurs in nonmodal optimal growth, where an
initial Orr mechanism can be followed by strong amplification over the favourable part
of the pulsation cycle \citep{pierOptimalEnergyGrowth2021}. Closely related behaviour
occurs in oscillatory Stokes layers \citep{biauTransientGrowthPerturbations2016,zhangIntracyclicInstabilityStokes2025}
and in pulsatile and oscillatory pipe flows \citep{xuNonlinearHydrodynamicInstability2020, xuNonmodalTransientGrowth2021}.
Across these configurations, the strongest disturbance amplification is preferentially
associated with the deceleration phase and can develop over only a fraction of the
pulsation cycle.

% review of nonlinear simulations to identify the gap
The nonlinear breakdown of TS waves in pulsatile channel flow has received
comparatively little attention. \citet{pierLinearNonlinearDynamics2017}
characterised the finite-amplitude primary wave in terms of \emph{cruising} and
\emph{ballistic} regimes. At low pulsation amplitudes, the primary wave remains
nonlinear throughout the cycle in the cruising regime. In the ballistic regime
at larger pulsation amplitudes, strong intracyclic amplification brings the wave
to nonlinear amplitude before it decays within the same period. Three-dimensional
simulations by \citet{singerNumericalSimulationsTransition1989} showed that strong
intracyclic amplification can trigger secondary disturbances and turbulent breakdown,
with a qualitative resemblance to secondary instability in steady flow. In those
simulations, however, the primary and secondary disturbances evolve on comparable
time scales, making a quasi-steady interpretation of their interaction inappropriate.
The nonlinear pathways by which energy passes from the primary wave to
three-dimensional motion remain unresolved in pulsatile channel flow. In steady
channel flow, such intermodal transfer has been quantified during secondary
instability \citep{saikiSpatialSimulationSecondary1993}. An energy transfer analysis
has also proved useful in the related problem of edge-state dynamics in the
oscillatory Stokes boundary layer, where exchanges among streaks, rolls and waves
reveal a periodically evolving self-sustaining process
\citep{sandovalEdgeStatesPeriodic2025}. It therefore remains unclear whether
pulsation merely modulates the classical orderly transition route or reorganises
the nonlinear pathway by which a finite-amplitude TS wave develops into broadband
three-dimensional motion.

% current paper: aim, finding and happy words
In the present study, we use direct numerical simulations to investigate the
three-dimensional breakdown of TS waves in pulsatile channel flow and compare it
with breakdown in steady channel flow. We initialise the three-dimensional simulations
with a controlled primary TS disturbance and weak three-dimensional perturbations
and vary the pulsation amplitude to examine its influence on transition. We follow
the nonlinear evolution of the two-dimensional primary wave, streamwise-invariant
streaky motions and three-dimensional disturbances. We also quantify energy transfer
among the streak, roll and two- and three-dimensional wave components. We find that
pulsation modifies both the timescale of transition and the pathway by which the
primary wave develops into broadband three-dimensional motion.
The remainder of this paper is organised as follows: \S\ref{sec:method}
describes the methodology, \S\ref{sec:result} presents the results and dicussion,
and \S\ref{sec:conclusion} summarizes the main findings of the study.

\section{Methodology}\label{sec:method}
\subsection{Problem formulation}
\begin{figure}
    \centering
    \includegraphics[width=\textwidth]{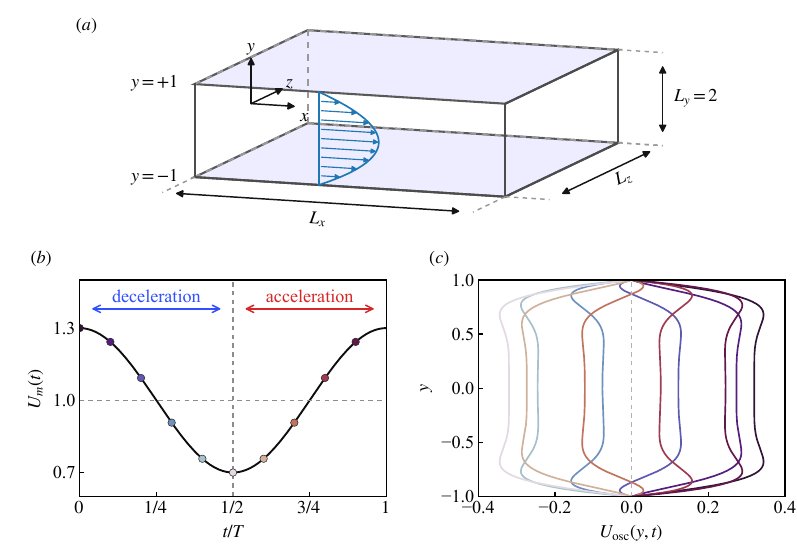}
    \caption{$(a)$ Schematic of the flow configuration, $(b)$ prescribed bulk velocity waveform,
    with the deceleration and acceleration phases indicated over one pulsation period, and
    $(c)$ oscillatory velocity component of the laminar base flow at $\Wom=10$ and $A_b=0.3$,
    evaluated at the phases indicated by the symbols in $(b)$. The steady velocity component of the laminar
    base flow is overlaid in $(a)$. }\label{fig:setup}
\end{figure}

We consider plane Poiseuille flow driven by a temporally varying and spatially
uniform streamwise pressure gradient. As shown in figure~\ref{fig:setup}$(a)$,
$x$, $y$ and $z$ denote the streamwise, wall-normal and spanwise coordinates,
respectively. We use the channel half-height $h$ and the time-averaged bulk
velocity $\overline{U}_m$ as the length and velocity scales. The corresponding
Reynolds number is
\begin{equation}
    \Rey=\frac{\overline{U}_m h}{\nu}
\end{equation}
where $\nu$ is the kinematic viscosity. The dimensionless Navier--Stokes
equations are
\begin{subequations}
    \begin{align}
    \frac{\partial\boldsymbol{u}}{\partial t} + \left(\boldsymbol{u}\cdot\bnabla \right) \boldsymbol{u} &= -\nabla p + \frac{1}{\Rey}\bnabla^2 \boldsymbol{u}, \label{eq:ns}\\
    \bnabla\cdot \boldsymbol{u} &= 0, \label{eq:continuity}
    \end{align}
\end{subequations}
where $\boldsymbol{u}=(u, v, w)$ is the velocity field and $p$ is the pressure.
No-slip boundary conditions are imposed at the channel walls $y=\pm 1$.
Throughout this paper, $\langle f\rangle$ denotes the spatial average of $f$
over the entire computational domain. Subscripts indicate the directions of
averaging. For example, $\langle f\rangle_x$ and $\langle f\rangle_{x,z}$
denote the streamwise average and the average over the streamwise--spanwise
plane, respectively.

We adjust the streamwise pressure gradient so that the instantaneous bulk
velocity follows the sinusoidal waveform shown in figure~\ref{fig:setup}$(b)$,
\begin{equation}
    U_m(t) = 1 + A_b\cos(\Omega t), \label{eq:Um}
\end{equation}
where $A_b$ is the pulsation amplitude and $\Omega$ is the angular frequency.
The pulsation period is $T=2\pi/\Omega$. With this phase convention, the bulk
flow decelerates during the first half of the cycle and accelerates during the
second, as indicated by the sign of $dU_m/dt$.

The corresponding laminar base flow is unidirectional, with
$\boldsymbol{U}_b=(U_b, 0, 0)$ and
\begin{equation}
    U_b(y, t) = \frac{3}{2}(1-y^2) + A_b \Re\left[\mathcal{W}(y;\Wom)\exp\left(i\Omega t\right)\right],\label{eq:Ub}
\end{equation}
where
\begin{equation}
    \mathcal{W}(y;\Wom) = \frac{\cosh(\sqrt{i}\Wom y)/\cosh(\sqrt{i}\Wom) - 1}{\tanh(\sqrt{i}\Wom)/\sqrt{i}\Wom - 1}.
\end{equation}
Here, $\Re[\cdot]$ denotes the real part. The base flow consists of a steady
parabolic component and an oscillatory component $U_{\mathrm{osc}}$, illustrated
in figure~\ref{fig:setup}$(a)$ and $(c)$, respectively. The Womersley number
characterises the pulsation frequency and is defined by
\begin{equation}
    \Wom = \frac{h}{\delta} = h\sqrt{\frac{\Omega}{\nu}},
\end{equation}
where $\delta=\sqrt{\nu/\Omega}$ is the characteristic thickness of the Stokes
layer near the wall. The base flow satisfies $\boldsymbol{U}_b(y,t+T)=\boldsymbol{U}_b(y,t)$, and
the coefficients of the linear disturbance equations inherit this periodicity.
\subsection{Linear stability analysis (LSA)}\label{sec:lsa}
To examine the evolution of infinitesimal disturbances about the laminar base flow,
we decompose the velocity and pressure fields as
$\boldsymbol{u}=\boldsymbol{U}_b+\boldsymbol{u}^\prime$ and $p=p_b+ p^\prime$.
Substituting these expressions into (\ref{eq:ns}) and (\ref{eq:continuity})
and retaining terms linear in the disturbances gives the linearised
Navier--Stokes equations
\begin{subequations}
\begin{align}
\frac{\partial\boldsymbol{u}^\prime}{\partial t}
+\left(\boldsymbol{u}^\prime\cdot\nabla\right)\boldsymbol{U}_b
+\left(\boldsymbol{U}_b\cdot\nabla\right)\boldsymbol{u}^\prime
&=
-\nabla p^\prime+\frac{1}{\Rey}\nabla^2\boldsymbol{u}^\prime,
\label{eq:lns}\\
\nabla\cdot\boldsymbol{u}^\prime &= 0.
\label{eq:lcontinuity}
\end{align}
\end{subequations}
Since the base flow is homogeneous in the streamwise and spanwise directions,
Fourier components with different wavenumber pairs evolve independently.
We may therefore consider a disturbance of the form
\begin{equation}
\boldsymbol{u}^\prime(x,y,z,t)
=
\hat{\boldsymbol{u}}(y,t)
\exp\!\left[i(k_xx+k_zz)\right]
+\mathrm{c.c.},
\label{eq:normalmode}
\end{equation}
where $k_x$ and $k_z$ are the streamwise and spanwise wavenumbers, respectively,
and $\mathrm{c.c.}$ denotes the complex conjugate. Projection onto the
divergence-free velocity space eliminates the pressure and gives the evolution
equation for the Fourier amplitude $\hat{\boldsymbol{u}}$,
\begin{equation}
\frac{\partial\hat{\boldsymbol{u}}}{\partial t}
=
\mathcal{L}(t)\hat{\boldsymbol{u}},
\label{eq:lds}
\end{equation}
subject to the no-slip boundary condition $\hat{\boldsymbol{u}}(\pm1,t)=0$.
The linear operator $\mathcal{L}(t)$ inherits the temporal periodicity of the
base flow, $\mathcal{L}(t+T)=\mathcal{L}(t)$. In the steady limit $A_b=0$,
the operator is time independent.

For an initial condition $\hat{\boldsymbol{u}}_0$ prescribed at $t=0$, the solution
of (\ref{eq:lds}) is
$\hat{\boldsymbol{u}}(t)=\boldsymbol{\Phi}(t)\hat{\boldsymbol{u}}_0$, where
$\boldsymbol{\Phi}(t)$ denotes the linear evolution operator. Over one pulsation
period, this operator defines the monodromy operator
$\mathcal{M}=\boldsymbol{\Phi}(T)$, whose eigenvalues govern the asymptotic
behaviour. For a Floquet mode, the initial condition satisfies
\begin{equation}
    \mathcal{M}\hat{\boldsymbol{u}}_0
    =
    \mu\hat{\boldsymbol{u}}_0,
    \label{eq:evp}
\end{equation}
where $\mu$ is the Floquet multiplier and $\hat{\boldsymbol{u}}_0$ is the
corresponding eigenvector at the reference phase $t=0$. The mode evolves as
\begin{equation}
    \hat{\boldsymbol{u}}(t)
    =
    \hat{\boldsymbol{v}}(t)\exp(-i\omega t),
    \label{eq:floquetform}
\end{equation}
where $\hat{\boldsymbol{v}}(t+T)=\hat{\boldsymbol{v}}(t)$ and $\omega=\omega_r+i\omega_i$
is the complex Floquet frequency. Since $\mu=\exp(-i\omega T)$, the temporal
growth rate is $\omega_i=\ln|\mu|/T$. From cycle to cycle, the mode grows for
$\omega_i>0$ ($|\mu|>1$), decays for $\omega_i<0$ ($|\mu|<1$), and is neutrally
stable for $\omega_i=0$ ($|\mu|=1$).

For $k_z=0$, we obtain the leading Floquet multiplier and the corresponding
two-dimensional TS mode by power iteration. At each iteration, we evaluate the
action of $\mathcal{M}$ by integrating equation~\eqref{eq:lds} over one pulsation
period. We use Chebyshev collocation in the wall-normal direction and a
second-order Crank--Nicolson scheme with a uniform time step $\Delta t=T/N_t$.
Unless otherwise stated, we use $144$ Chebyshev collocation points and
$N_t=5\times10^4$ time steps per pulsation period. Power iteration is continued
until the relative residual falls below $10^{-10}$. Starting from the converged
mode at the reference phase, we integrate equation~\eqref{eq:lds} over one
additional period to recover the intracyclic evolution of the mode. The
corresponding disturbance kinetic energy is defined as
\begin{equation}
    E^\prime=\left\langle\frac{1}{2}\boldsymbol{u}^\prime\cdot\boldsymbol{u}^\prime \right\rangle.
\end{equation}
Figure~\ref{fig:lsa}$(a)$ compares the computed neutral stability boundary with
the results of \citet{pierLinearNonlinearDynamics2017}. Temporal convergence of
the Floquet calculation is documented in Appendix~\ref{app:temporal}.

\subsection{Direct numerical simulation (DNS)}
\label{sec:dns}
% Retau = 302 based on Dean correlation
We compute the nonlinear evolution by direct numerical simulation using the
spectral framework Dedalus \citep{burnsDedalusFlexibleFramework2020}. We use
Fourier expansions in the streamwise and spanwise directions and a Chebyshev
expansion in the wall-normal direction. The nonlinear terms are evaluated
pseudo-spectrally using the $3/2$ dealiasing rule. We impose periodic boundary
conditions in the streamwise and spanwise directions and no-slip conditions at
the channel walls $y=\pm1$. The bulk velocity is prescribed by \eqref{eq:Um}.
For time integration, we use the four-stage, third-order semi-implicit
Runge--Kutta (RK443) scheme with a fixed time step corresponding to
$N_t=4\times10^4$ steps per pulsation period. For the steady case, we use the
same reference period $T$ as for the pulsatile cases at $\Wom=10$.

The DNS are performed at $\Rey=5000$. The principal pulsatile cases have
$\Wom=10$ and $A_b=0.08$, $0.20$ and $0.30$, with an additional case at
$A_b=0.15$ for the energy-transfer comparison in \S~\ref{sec:etransfer}.
The case $A_b=0$ provides the steady reference. In all cases, the primary
disturbance is the two-dimensional TS mode with $(k_x,k_z)=(1, 0)$. We introduce
this mode at $t=0$ in the steady case and at $t=t_{\min}$ in each pulsatile
case, when the linear disturbance energy reaches its intracyclic minimum during
deceleration (see \S~\ref{sec:2d}). The TS mode is normalised to an initial
energy $E^\prime_{\mathrm{TS}}=10^{-5}$.

The two-dimensional simulations of the nonlinear evolution of the primary wave
use a domain $L_x\times L_y=2\pi\times 2$ with $N_x\times N_y=192\times 144$
spectral modes. The domain contains one wavelength of the $k_x=1$ primary wave
and permits the development of its nonlinear harmonics. The three-dimensional
simulations of secondary instability and breakdown use a domain
$L_x\times L_y\times L_z=4\pi\times 2\times 2\pi$ with
$N_x\times N_y \times N_z=384\times 144 \times 384$ spectral modes.
The doubled streamwise extent admits the $k_x=1/2$ subharmonic of the primary
wave while retaining the same streamwise resolution as in the two-dimensional
calculations. To break spanwise symmetry, we superpose a weak spanwise-dependent
perturbation on the primary disturbance in the three-dimensional simulations.
This perturbation is restricted to low-wavenumber Fourier modes and has initial
energy $E^{\prime}_{3D}=10^{-10}$. We use the same spatial realisation in all
three-dimensional cases. In the steady reference case, the friction Reynolds
number of the final turbulent state is $\Rey_{\tau}=u_{\tau} h/\nu\simeq 300$,
where $u_{\tau}$ is the friction velocity. In units of the friction length
$l_\nu=\nu/u_{\tau}$, the grid spacings are $\Delta x^+=9.89$,
$0.018\leq\Delta y^+\leq6.59$ and $\Delta z^+=4.94$.

\section{Results and discussion}\label{sec:result}
We examine how pulsation modifies the linear intracyclic amplification and
nonlinear evolution of the two-dimensional primary TS wave (\S\ref{sec:2d}).
We then follow the development of secondary instability and examine how pulsation
affects the timing and structure of three-dimensional breakdown
(\S\ref{sec:3d}). The energy analysis relates these changes in disturbance
organisation to production from the instantaneous mean shear and nonlinear
transfer among disturbance components during breakdown (\S\ref{sec:etransfer}).

\subsection{Intracyclic growth and nonlinear evolution of the primary TS wave}\label{sec:2d}
% figure 2 + table 1: linear intracyclic amplification
\begin{figure}
    \centering
    \includegraphics{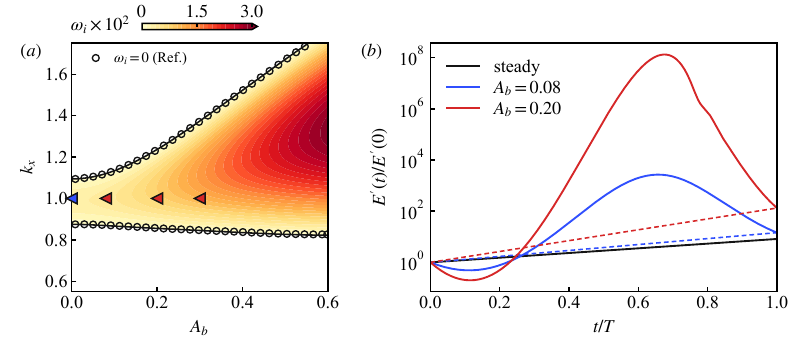}
    \caption{Linear stability of the primary TS wave at $\Rey=5000$ and $\Wom=10$.
    $(a)$ Temporal growth rate $\omega_i$ in the $(A_b,k_x)$ plane. Open circles
    denote the previously reported neutral boundary $\omega_i=0$
    \citep{pierLinearNonlinearDynamics2017}, and triangles mark the four cases
    listed in table~\ref{tab:DNS}. $(b)$ Normalised disturbance energy $E'(t)/E'(0)$
    over one pulsation period at $k_x=1$. Dashed lines indicate the cycle-to-cycle
    growth $E'\sim\exp(2\omega_i t)$.}\label{fig:lsa}
\end{figure}
Figure~\ref{fig:lsa} shows the linear stability characteristics of the primary
TS branch at $\Rey=5000$ and $\Wom=10$. The neutral boundary in
figure~\ref{fig:lsa}(a) agrees closely with that reported by
\citet{pierLinearNonlinearDynamics2017}. In the steady limit, the temporal
growth rate is greatest at a streamwise wavenumber close to $k_x=1$. Over the
range of pulsation amplitudes considered here, this wavenumber shifts only
slightly towards larger $k_x$, whereas the maximum growth rate increases
appreciably. We therefore select $k_x=1$ for all cases to fix the primary
wavelength and isolate the influence of pulsation amplitude.
Figure~\ref{fig:lsa}(b) shows that, in the pulsatile cases, the amplification
of disturbance energy within a cycle far exceeds the net growth over one
period described by the Floquet exponent, consistent with the intracyclic
amplification reported by \citet{singerNumericalSimulationsTransition1989}
and \cite{pierLinearNonlinearDynamics2017}. For each pulsatile case,
$E'_{\min}$ and $E'_{\max}$ denote the minimum and maximum disturbance energies
over one cycle, attained at $t_{\min}$ and $t_{\max}$, respectively. As shown
in table~\ref{tab:DNS}, $E'_{\max}/E'_{\min}$ increases from
$5.51\times 10^{3}$ at $A_b=0.08$ to $6.00\times 10^{12}$ at $A_b=0.30$,
while $t_{\min}$ varies only weakly and remains within the deceleration phase.
We therefore initialise each pulsatile simulation at $t=t_{\min}$.
\begin{table}
    \centering
    \renewcommand{\arraystretch}{1.15}
    \begin{tabular}{c c c c}
        $A_b$ & $t_{\min}/T$ &  $E^{\prime}_{\max}/E^{\prime}_{\min}$ &  2D regime  \\
        \midrule
        $0.00$ (steady) & 0.0000 & $8.22\times 10^{0}$ & N/A \\
        $0.08$ &  0.1120 &  $5.51\times 10^{3}$ & cruising \\
        $0.20$ &  0.1148 &  $6.70\times 10^{8}$ & ballistic \\
        $0.30$ &  0.1129 &  $6.00\times 10^{12}$ & ballistic \\
    \end{tabular}
    \caption{Linear intracyclic amplification and two-dimensional nonlinear response of the primary TS wave at $\Rey=5000$, $\Wom=10$ and $k_x=1$.}
    \label{tab:DNS}
\end{table}

\begin{figure}
    \centering
    \includegraphics{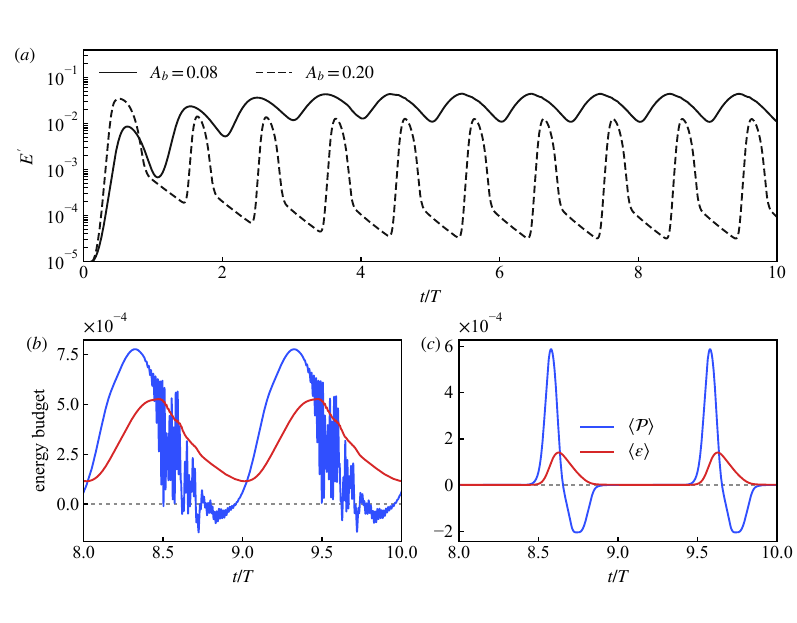}
    \caption{Nonlinear evolution of the primary TS wave in two-dimensional DNS at
    $\Rey=5000$, $\Wom=10$ and $k_x=1$. $(a)$ Disturbance energy $E'$ for the
    cruising ($A_b=0.08$) and ballistic ($A_b=0.20$) cases. $(b,c)$ Spatially
    averaged production and viscous dissipation over the final two periods for
    the cruising and ballistic cases, respectively.}
    \label{fig:dns2dbudget}
\end{figure}

% figure 3 cruising versus ballistic nonlinear response
The two-dimensional simulations (figure~\ref{fig:dns2dbudget}) recover the two
finite-amplitude regimes reported by \citet{pierLinearNonlinearDynamics2017}.
At $A_b=0.08$, the primary wave approaches a cruising regime in which nonlinear
effects persist throughout the cycle and the base flow pulsation continuously
modulates the wave amplitude. At $A_b=0.20$, the response is ballistic.
Within each cycle, linear intracyclic amplification brings the low-amplitude
disturbance to finite amplitude. Nonlinear saturation limits the resulting
burst, and the subsequent acceleration phase promotes its decay.
In the cruising case, figure~\ref{fig:dns2dbudget}$(a)$ shows small, rapid
oscillations superposed on the slowly varying disturbance energy over part of
the cycle. Similar fluctuations were reported by
\citet{pierLinearNonlinearDynamics2017} near the transition between cruising
and ballistic dynamics.

The production and dissipation histories in
figure~\ref{fig:dns2dbudget}$(b,c)$ account for the cruising and ballistic
responses through the disturbance energy balance
\begin{equation}
    \frac{\mathrm{d}E'}{\mathrm{d}t}
    =
    \langle \mathcal{P} \rangle
    -
    \langle \varepsilon \rangle ,
    \label{eq:2d_energy_budget}
\end{equation}
where $\mathcal{P}=-u'v'\,\partial U_b/\partial y$ denotes production from
the laminar base flow and $\varepsilon$ denotes viscous dissipation. In the
cruising regime, production and dissipation contribute throughout the cycle.
Over part of the cycle, production oscillates rapidly and repeatedly changes
sign, giving rise to the small fluctuations in disturbance energy in
figure~\ref{fig:dns2dbudget}$(a)$. Dissipation varies more smoothly and
remains a sink throughout. In the ballistic regime, the energy exchange is
concentrated within a much shorter part of the cycle. A sharp peak in positive
production drives the rapid increase of $E'$. Production then briefly becomes
negative, returning energy to the laminar base flow and contributing, together
with viscous dissipation, to the decay of $E'$.

\begin{figure}
    \centering
    \includegraphics{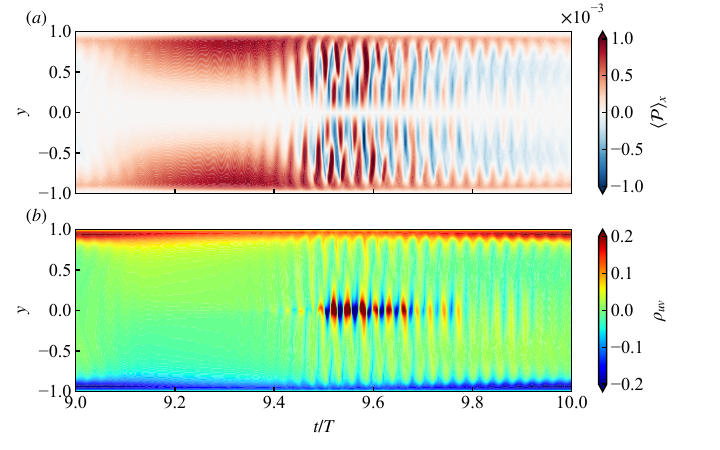}
    \caption{Wall-normal and temporal variation of
    $(a)$ the streamwise-averaged production $\langle\mathcal{P}\rangle_x$ and
    $(b)$ the correlation coefficient $\rho_{uv}$ between the streamwise and
    wall-normal disturbance velocities in the two-dimensional cruising case
    ($A_b=0.08$) over $9\leq t/T\leq10$.}
    \label{fig:production_correlation}
\end{figure}

% figure 4 phase-dependent production mechanism
Figure~\ref{fig:production_correlation} shows how the streamwise-averaged
production varies across the channel in the cruising regime, together with the
local velocity correlation coefficient
\begin{equation}
    \rho_{uv}(y,t)
    =
    \frac{\langle u'v'\rangle_x}
    {\sqrt{\langle u'^2\rangle_x\langle v'^2\rangle_x}} .
    \label{eq:rho_uv}
\end{equation}
Before the rapid oscillations begin, production is predominantly positive
and concentrated towards the channel walls. Around $t/T\simeq 9.5$, alternating
regions of positive and negative production develop in the wall-normal direction,
accompanied by rapid sign changes in $\rho_{uv}$. Since the laminar base flow
shear varies smoothly on the pulsation time scale, the much faster variations
in $\langle \mathcal{P}\rangle_x$ are associated primarily with the changing
correlation between $u'$ and $v'$. The sign changes in $\rho_{uv}$ are
consistent with changes in the relative phase of these velocities.

% the bridge to 3.2
In steady channel flow, the primary TS wave may attain a finite-amplitude
state before becoming susceptible to secondary instability and subsequent
three-dimensional breakdown
\citep{stuartNonlinearMechanicsHydrodynamic1958,
kozlovDevelopmentFiniteamplitudeDisturbances1984,
herbertSecondaryInstabilityBoundary1988,
zangNumericalExperimentsStability1989}. In pulsatile flow, the primary wave
amplitude is continuously modulated in the cruising regime and passes between
low-amplitude and nonlinear states within each cycle in the ballistic regime.
Three-dimensional disturbances may therefore develop while the primary wave
is still undergoing rapid intracyclic amplification.
\citet{singerNumericalSimulationsTransition1989} similarly observed that
primary and secondary disturbances can evolve on comparable time scales in
pulsatile channel flow. To follow their evolution through breakdown, we
introduce weak three-dimensional disturbances together with the primary TS
wave at $t_{\min}$ in each pulsatile case.

\subsection{Secondary instability and three-dimensional breakdown}\label{sec:3d}
% figure 5
\begin{figure}
    \centering
    \includegraphics{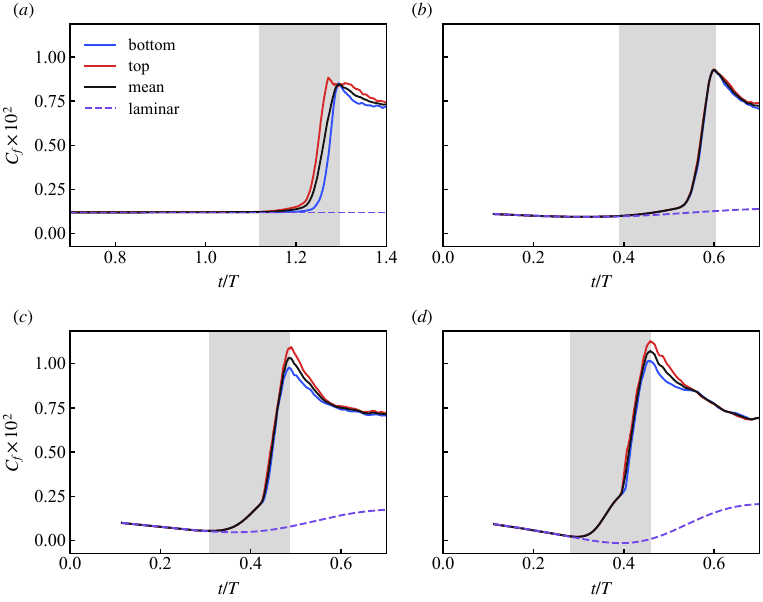}
    \caption{Skin-friction coefficient $C_f$ during three-dimensional transition
    for $(a)$ steady flow and $(b-d)$ $A_b=0.08$, $0.20$ and $0.30$, respectively.
    Each panel shows the values at the bottom and top walls, their mean
    and the corresponding laminar prediction. Shading indicates the rapid breakdown
    interval $t_1 \leq t \leq t_2$.}
    \label{fig:dns3d_skin_friction}
\end{figure}

We evaluate the skin-friction coefficient $C_f$ from the plane-averaged shear
stress at each wall and use the mean of the bottom and top wall values to
characterise rapid breakdown (figure~\ref{fig:dns3d_skin_friction}). In each
case, the mean $C_f$ remains close to the laminar value before rising rapidly
to a pronounced maximum. We define $t_1$ as the first instant at which the
mean $C_f$ differs by $2\,\%$ from the laminar value and $t_2$ as the time of
the subsequent maximum in the mean $C_f$. These times delimit the rapid
breakdown interval $t_1\leq t\leq t_2$. During this interval, the skin-friction
signals at the two walls begin to differ, most visibly in the steady case,
indicating a transient loss of reflection symmetry about the channel
centreline. This asymmetry accompanies the development of three-dimensional
disturbances. Identifying a particular secondary instability pattern would
require information about their spatial structure.

% table 2
\begin{table}[!bp]
    \centering
    \renewcommand{\arraystretch}{1.15}
    \begin{tabular}{c c c c c c}
        $A_b$ & $t_1/T$ & $t_2/T$ & $E^\prime(t_1)$ & $E^\prime(t_2)$ & $(t_2-t_1)/T$ \\
        \midrule
        $0.00$ & $1.1198$ & $1.2958$ & $4.15\times 10^{-4}$ & $6.09\times 10^{-2}$ & $0.1760$ \\
        $0.08$ & $0.3913$ & $0.6010$ & $5.42\times 10^{-4}$ & $6.22\times 10^{-2}$ & $0.2098$ \\
        $0.20$ & $0.3098$ & $0.4846$ & $8.34\times 10^{-4}$ & $7.07\times 10^{-2}$ & $0.1748$ \\
        $0.30$ & $0.2831$ & $0.4584$ & $1.03\times 10^{-3}$ & $6.65\times 10^{-2}$ & $0.1753$ \\
    \end{tabular}
    \caption{Characteristic times and disturbance energies delimiting the three-dimensional breakdown interval for the steady and pulsatile cases.}
    \label{tab:rp}
\end{table}

% figure 6
\begin{figure}
    \centering
    \includegraphics{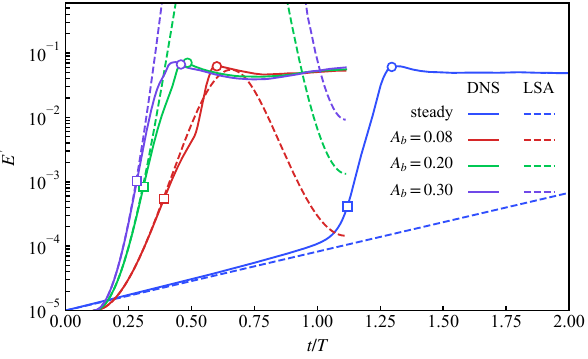}
    \caption{Evolution of the disturbance energy $E'$ in the three-dimensional DNS
    (solid lines) and the corresponding linear predictions (dashed lines) for
    steady flow and $A_b=0.08$, $0.20$ and $0.30$. Squares and circles mark the
    beginning ($t_1$) and end ($t_2$) of the rapid breakdown interval, respectively.}
    \label{fig:dns3d_perturbation_energy}
\end{figure}

In figure~\ref{fig:dns3d_perturbation_energy}, the disturbance energy in the DNS
departs appreciably from the corresponding linear evolution before $t_1$, while
the mean skin friction is still close to its laminar value. Nonlinear
interactions can thus modify the disturbance field substantially before the
associated momentum redistribution produces a marked response at the wall.
Pulsation advances breakdown considerably. Both $t_1$
and $t_2$ occur progressively earlier with increasing $A_b$, consistent with the
strong intracyclic amplification established in \S\ref{sec:2d}. As summarised in
table~\ref{tab:rp}, however, the duration $(t_2-t_1)/T$ is comparable across all
four cases, as is $E'(t_2)$. Pulsation primarily shortens the evolution leading
to rapid breakdown, with less effect on the duration of breakdown itself.
We compare the evolution within this interval using the normalised time
\begin{equation}
    \hat{t}=\frac{t-t_1}{t_2-t_1}
\end{equation}

\begin{figure}
    \centering
    \includegraphics{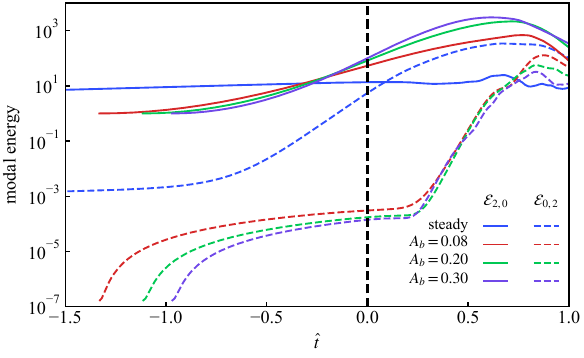}
    \caption{Evolution of selected Fourier-mode energies for steady flow and
    $A_b=0.08$, $0.20$ and $0.30$. Solid lines show the energy $\mathcal{E}_{2,0}$
    of the primary TS mode, and dashed curves show the energy $\mathcal{E}_{0,2}$
    of the selected streamwise-invariant mode. In normalised time
    $\hat{t}=(t-t_1)/(t_2 - t_1)$, the vertical dashed line at $\hat{t}=0$ marks
    the beginning of the rapid breakdown interval.}
    \label{fig:dns3d_modal_energy}
\end{figure}

The energies of selected Fourier modes in figure~\ref{fig:dns3d_modal_energy}
quantify the disturbance organisation during breakdown.
For a mode with streamwise and spanwise indices $(i,j)$, we define
\begin{equation}
    \mathcal{E}_{i,j}(t)
    =
    \frac{1}{2E'_{\mathrm{TS}}}
    \int_{-1}^{1}
    \left|
    \widehat{\boldsymbol{u}'}_{i,j}(y,t)
    \right|^2
    \,\mathrm{d}y ,
\end{equation}
where $\widehat{\boldsymbol{u}'}_{i,j}$ denotes the corresponding Fourier component
of the disturbance velocity and $E'_{\mathrm{TS}}$ is the initial energy of the
primary TS wave. The indices $(i,j)$ denote
multiples of the fundamental streamwise and spanwise wavenumbers $2\pi/L_x$ and
$2\pi/L_z$, respectively. Thus, $(2,0)$ corresponds to the imposed $k_x=1$
primary TS wave, whereas $(0,2)$ is the first prominent streamwise-invariant
spanwise mode. Since the primary TS wave is two-dimensional and spanwise uniform,
the growth of $\mathcal{E}_{0,2}$ directly measures the emergence of spanwise
modulation elongated in the streamwise direction during secondary development. In the steady
case, this component grows over an extended interval before $\hat{t}=0$ and becomes
comparable with the primary wave contribution before rapid breakdown. The
disturbance has therefore already departed substantially from the original
two-dimensional TS structure when the breakdown interval begins. With increasing
$A_b$, by contrast, the growth of the $(0,2)$ mode is progressively delayed, while
$\mathcal{E}_{2,0}$ undergoes much stronger amplification and remains the dominant
contribution over a larger fraction of the breakdown interval. The $A_b=0.08$ case
exhibits intermediate behaviour. Although the breakdown intervals have comparable
durations, they begin with qualitatively different modal content. The steady flow
has a strong streamwise-invariant response, whereas the pulsatile cases retain a
much stronger contribution from the amplified primary TS wave. Pulsation thus
appears to alter both the timing of transition and the intermediate organisation
of the disturbance during three-dimensional breakdown.

% figure 7

\begin{figure}
    \centering
    \includegraphics{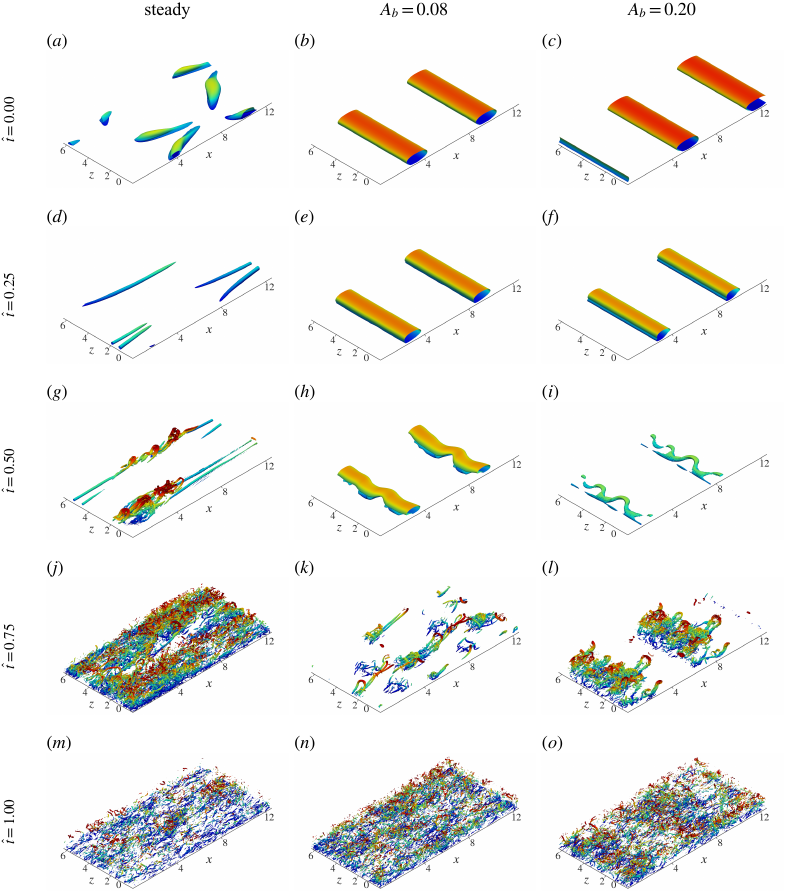}
    \caption{Evolution of vortical structures in the upper half-channel during rapid
    breakdown. Columns show steady flow, $A_b=0.08$ and $0.20$ from left to right.
    Rows show $\hat{t}=0$, $0.25$, $0.50$, $0.75$ and $1$ from top to bottom.
    Isosurfaces of negative $\lambda_2$ are coloured by the distance $1-y$ from
    the top wall. The $\lambda_2$ thresholds for each row, listed in column order,
    are $(-0.02,-0.02,-0.02)$, $(-0.1,-0.05,-0.1)$, $(-0.5,-0.1,-0.5)$,
    $(-10,-8,-10)$ and $(-10,-10,-10)$.}
    \label{fig:dns3d_structure_evolution}
\end{figure}

% figure 8
The modal reorganisation in figure~\ref{fig:dns3d_modal_energy} is also evident
in the vortical structures in figure~\ref{fig:dns3d_structure_evolution}.
At $\hat{t}=0$, the steady case has already departed substantially from the
two-dimensional TS wave. Localised three-dimensional structures have a pronounced
streamwise orientation, with elongated legs and $\Lambda$-like forms.
These structures are consistent with classical secondary instability in steady
channel flow, where the finite-amplitude TS wave gives rise to three-dimensional
$\Lambda$ vortices together with a strong streamwise-invariant response before the
final breakdown \citep{saikiSpatialSimulationSecondary1993,
sandhamLateStagesTransition1992}. This streamwise organisation persists over a
significant part of the breakdown interval. At
$\hat{t}=0.25$, the dominant structures are long and slender in the streamwise
direction, while by $\hat{t}=0.50$ localised regions of vortical motion at finer
scales appear alongside these elongated structures. This progression is qualitatively
consistent with the late stages of orderly transition described by
\citet{sandhamLateStagesTransition1992}, in which deformation of the
$\Lambda$-vortices and the associated shear layers precedes the generation of
progressively smaller scales. By $\hat{t}=0.75$, the steady case exhibits a rapid
proliferation of small-scale vortical structures over much of the wall-parallel
domain, and by $\hat{t}=1$ the preceding orderly organisation has largely been
lost.

The pulsatile cases begin from a qualitatively different state. At $\hat{t}=0$
and $0.25$, both $A_b=0.08$ and $0.20$ remain dominated by structures oriented
nearly along the spanwise direction, with the characteristic spacing of the
amplified primary TS wave. At $\hat{t}=0.50$, they become strongly sinuous and
three-dimensional. The subsequent evolution differs between the two amplitudes.
For $A_b=0.08$, distinct structures oriented along the streamwise direction
emerge by $\hat{t}=0.75$, partly resembling the intermediate stage in the steady
case. This reorganisation is much less evident for $A_b=0.20$, where the
distorted TS-like structures break down into more compact, localised
three-dimensional vortical packets without an equally prominent elongated stage.
The $A_b=0.08$ case retains part of the classical sequence in steady flow,
whereas stronger pulsation makes this intermediate streamwise organisation less
prominent. By
$\hat{t}=1$, all three cases have developed densely populated three-dimensional
vortical fields. The principal difference lies in the sequence of structures
leading to this state. Consistent with the modal evidence in
figure~\ref{fig:dns3d_modal_energy}, increasing pulsation favours more direct
deformation and fragmentation of the amplified primary wave, with a less
prominent intermediate stage of streamwise organisation.

% figure 9
\begin{figure}
    \centering
    \includegraphics{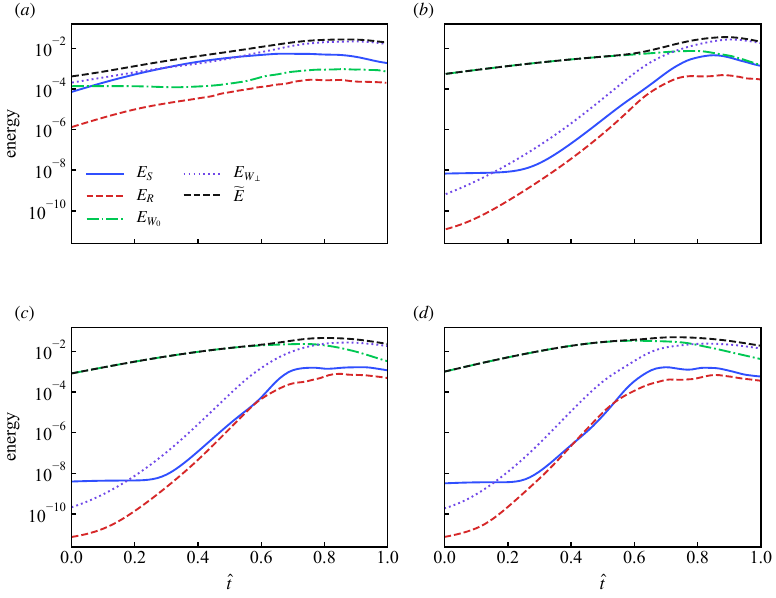}
    \caption{Component energies during the rapid breakdown interval for $(a)$ steady
    flow and $(b-d)$ $A_b=0.08$, $0.20$ and $0.30$, respectively. The curves show
    the energies of the streak ($E_S$), roll ($E_{R}$), two-dimensional wave
    ($E_{W_0}$) and three-dimensional wave ($E_{W_\perp}$). Their sum $\tilde{E}$
    is the kinetic energy of fluctuations about the instantaneous plane-averaged
    velocity.}
    \label{fig:dns3d_energy_partition}
\end{figure}

To quantify the structural evolution in figure~\ref{fig:dns3d_structure_evolution},
we partition the disturbance field using a form of the streak--roll--wave
decomposition commonly used to distinguish
streamwise-invariant and streamwise-dependent motions in wall-bounded shear flows
\citep{hamiltonRegenerationMechanismsNearwall1995,
sandovalEdgeStatesPeriodic2025}. Since the primary TS wave remains dynamically
important, we further separate the wave field into two- and three-dimensional
contributions. By the beginning of breakdown, the finite-amplitude disturbance
has also appreciably distorted the streamwise--spanwise mean profile. We remove
this mean distortion by defining
\begin{equation}
    \widetilde{\boldsymbol{u}}
    =
    \boldsymbol{u}-\langle\boldsymbol{u}\rangle_{x,z},
\end{equation}
which is decomposed as
\begin{equation}
    \widetilde{\boldsymbol{u}}
    =
    \boldsymbol{u}_{S}
    +\boldsymbol{u}_{R}
    +\boldsymbol{u}_{W_0}
    +\boldsymbol{u}_{W_\perp}.
\end{equation}
Here,
$\boldsymbol{u}_{S}=(\langle\widetilde{u}\rangle_x,0,0)$ and
$\boldsymbol{u}_{R}=(0,\langle\widetilde{v}\rangle_x,
\langle\widetilde{w}\rangle_x)$ denote the streamwise-invariant streak and roll
components, respectively. The spanwise-uniform wave component
$\boldsymbol{u}_{W_0}=\langle\widetilde{\boldsymbol{u}}\rangle_z$ contains modes
with $k_x\neq0$ and $k_z=0$, including the primary TS wave and its streamwise
harmonics, while
$\boldsymbol{u}_{W_\perp}
=\widetilde{\boldsymbol{u}}
-\boldsymbol{u}_{S}
-\boldsymbol{u}_{R}
-\boldsymbol{u}_{W_0}$
contains the fully three-dimensional modes with $k_x\neq0$ and $k_z\neq0$.
The corresponding component energies are defined as
$E_\alpha=\langle
\tfrac{1}{2}\boldsymbol{u}_{\alpha}\boldsymbol{\cdot}\boldsymbol{u}_{\alpha}
\rangle$, where $\alpha=S,R,W_0,W_\perp$, and their sum is denoted by
$\widetilde{E}$.

The component energies in figure~\ref{fig:dns3d_energy_partition} quantify the
differences observed in the Fourier modes and vortical structures. In the steady
case, the streak energy $E_S$ is already appreciable at $\hat{t}=0$ and continues
to grow during breakdown, reaching a value well above that of the
two-dimensional wave $W_0$. The roll component remains considerably weaker, while
$W_\perp$ grows rapidly and ultimately contains the largest fraction of the
fluctuating energy. The sustained prominence of $E_S$ is consistent with the
elongated streamwise structures in
figure~\ref{fig:dns3d_structure_evolution}. For $A_b=0.08$, the early evolution
is dominated by $W_0$, reflecting the persistence of the amplified primary
TS wave. As breakdown proceeds, $E_{W_\perp}$ increases rapidly and the streak
energy also grows by several orders of magnitude, becoming appreciable towards
$\hat{t}\simeq0.7$--$0.8$. This coincides with the emergence of elongated
streamwise structures at $\hat{t}=0.75$ in figure~\ref{fig:dns3d_structure_evolution}.
At $A_b=0.20$ and $0.30$, $W_0$ remains prominent for longer during early
breakdown, while the streak contribution stays comparatively weak before
$W_\perp$ rises rapidly and dominates the late stage. Thus, $A_b=0.08$ retains
some of the intermediate streamwise organisation of the steady case. With
stronger pulsation, the two-dimensional wave remains more prominent until the
rapid growth of fully three-dimensional motion.

% figure 10
\begin{figure}
    \centering
    \includegraphics{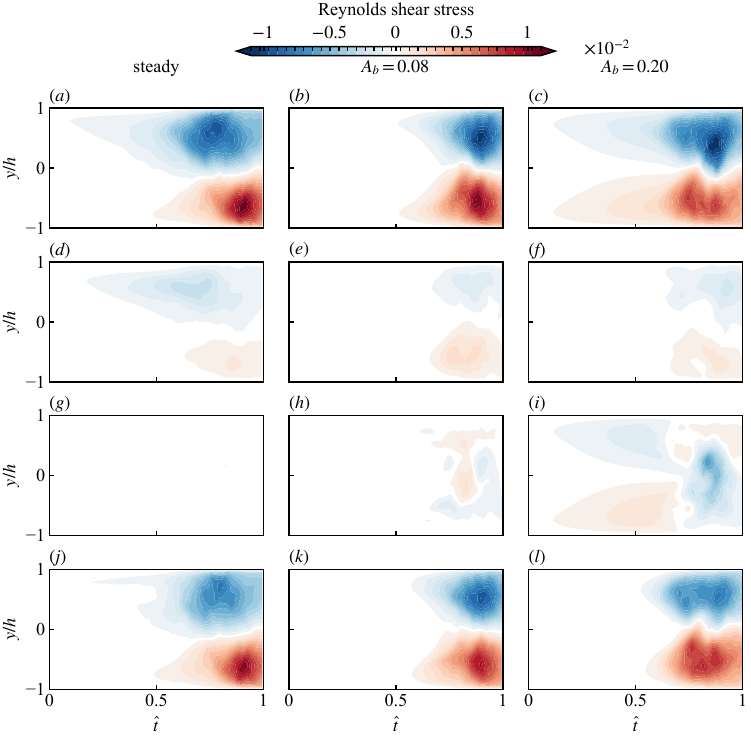}
    \caption{Wall-normal and temporal variation of the Reynolds shear stress during
    the rapid breakdown interval. Columns show steady flow, $A_b=0.08$ and $A_b=0.20$
    from left to right. Panels $(a-c)$ show the total Reynolds shear stress
    $\mathcal{R}$. The remaining rows show the contributions from $(d-f)$ the
    streak--roll correlation $\mathcal{R}_{SR}$, $(g-i)$ the two-dimensional wave
    $\mathcal{R}_{W_0}$ and $(j-l)$ the three-dimensional wave
    $\mathcal{R}_{W_\perp}$. All panels use the same signed colour scale.}
    \label{fig:dns3d_reynolds_stress}
\end{figure}

The contributions to wall-normal transport of streamwise momentum are given by
the Reynolds shear stresses in figure~\ref{fig:dns3d_reynolds_stress}.
For the disturbance field with the mean distortion removed, the total stress is
\begin{equation}
    \mathcal{R}
    =
    -\langle \widetilde{u}\widetilde{v}\rangle_{x,z}
    =
    \mathcal{R}_{SR}
    +\mathcal{R}_{W_0}
    +\mathcal{R}_{W_\perp},
\end{equation}
where
\begin{equation}
    \mathcal{R}_{SR}
    =
    -\langle u_S v_R\rangle_z,
    \qquad
    \mathcal{R}_{W_0}
    =
    -\langle u_{W_0}v_{W_0}\rangle_x,
    \qquad
    \mathcal{R}_{W_\perp}
    =
    -\langle u_{W_\perp}v_{W_\perp}\rangle_{x,z}.
\end{equation}
The streak--roll term arises from the correlation between the streamwise streak
velocity and the wall-normal roll velocity, whereas $W_0$ and $W_\perp$ provide
the corresponding momentum fluxes associated with the two- and three-dimensional
wave fields. Cross terms between these groups vanish under the
streamwise--spanwise average because the components occupy distinct Fourier sectors.

In the steady case, the streak--roll contribution becomes appreciable early in
breakdown, consistent with the strong streamwise organisation in
figures~\ref{fig:dns3d_structure_evolution} and
\ref{fig:dns3d_energy_partition}, whereas the contribution from $W_0$ remains
negligible. As $\hat{t}$ increases, however, $\mathcal{R}_{W_\perp}$ grows rapidly
and ultimately accounts for most of the Reynolds shear stress. Fully
three-dimensional motions therefore dominate the momentum flux during final
breakdown. At $A_b=0.08$, the streak--roll stress is weaker than in the steady
case, while a finite $W_0$ contribution develops before $W_\perp$ becomes
dominant. For $A_b=0.20$, the two-dimensional wave produces substantial Reynolds
shear stress during the early and intermediate stages, consistent with the
persistence of the amplified TS wave in figure~\ref{fig:dns3d_energy_partition}.
The streak-roll contribution remains comparatively weak, and $W_\perp$ dominates
the momentum transport only at later times. Increasing pulsation thus shifts
more of the earlier momentum transport from the streak-roll contribution towards
the two-dimensional wave. The similar stress distributions late in breakdown
are consistent with the comparable final wall friction, despite the different
intermediate disturbance organisations. Their energetic origin is examined in
\S\ref{sec:etransfer}.

\subsection{Energy dynamics during breakdown to turbulence}\label{sec:etransfer}
With the decomposition introduced in \S\ref{sec:3d}, each component energy
evolves through production from the instantaneous mean flow, nonlinear transfer
among disturbance components and viscous dissipation. Following the componentwise
energy framework of
\citet{sandovalEdgeStatesPeriodic2025}, projection of the momentum equations
onto each velocity component and integration over the computational domain give
\begin{equation}
    \frac{\mathrm{d}E_\alpha}{\mathrm{d}t}
    =
    P_\alpha
    +
    \sum_{\beta\neq\alpha} T_{\beta\rightarrow\alpha}
    -
    D_\alpha,
    \qquad
    \alpha=S,R,W_0,W_\perp .
\end{equation}
The production terms associated with the mean shear are
\begin{equation}
    P_S
    =
    -\left\langle
    u_S v_R \frac{\partial U}{\partial y}
    \right\rangle,
\end{equation}
and
\begin{equation}
    P_{W_0}
    =
    -\left\langle
    u_{W_0}v_{W_0}\frac{\partial U}{\partial y}
    \right\rangle,
    \qquad
    P_{W_\perp}
    =
    -\left\langle
    u_{W_\perp}v_{W_\perp}\frac{\partial U}{\partial y}
    \right\rangle ,
\end{equation}
where $U(y,t)=\langle u\rangle_{x,z}$ is the instantaneous
streamwise--spanwise mean velocity. The roll component has no direct production
from the mean shear. The nonlinear transfer from a donor component $\beta$ to a recipient component
$\alpha$ is denoted by $T_{\beta\rightarrow\alpha}$, with
\begin{equation}
    T_{\beta\rightarrow\alpha}
    =
    -T_{\alpha\rightarrow\beta},
\end{equation}
so that nonlinear transfer redistributes energy among the components without
changing their total energy. Positive $T_{\beta\rightarrow\alpha}$ denotes
a net transfer from $\beta$ to $\alpha$. The term
\begin{equation}
    D_\alpha
    =
    \frac{1}{\Rey}
    \left\langle
    \nabla\boldsymbol{u}_\alpha:
    \nabla\boldsymbol{u}_\alpha
    \right\rangle
\end{equation}
denotes viscous dissipation. The pressure and spatial transport terms vanish
after integration over the periodic directions and across the impermeable
walls. The budget separates direct extraction from the evolving mean shear
from nonlinear redistribution among the streak, roll and two- and
three-dimensional wave components.

% figure 11
\begin{figure}
    \centering
    \includegraphics{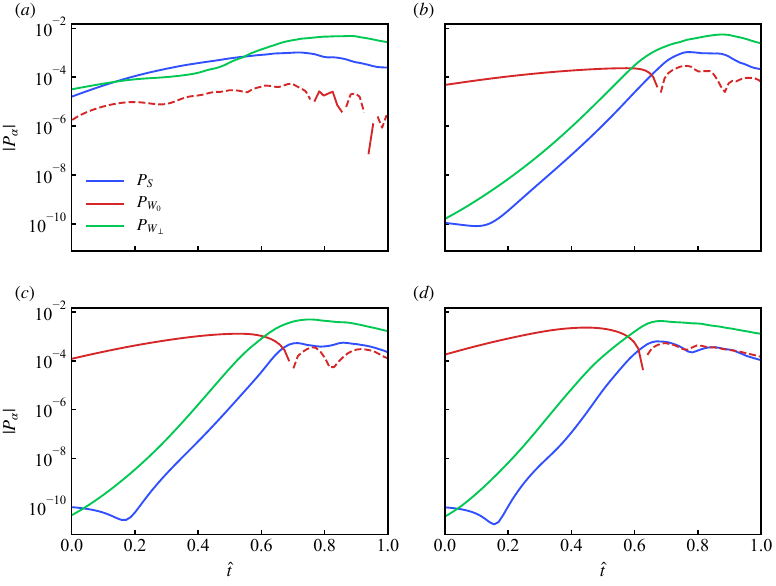}
    \caption{Componentwise production during the breakdown interval for $(a)$ steady flow
    and $(b-d)$ $A_b=0.08$, $0.20$ and $0.30$, respectively. Shown are the magnitudes
    of the production terms associated with the streak, two-dimensional wave and
    three-dimensional wave components, $P_S$, $P_{W_0}$ and $P_{W_\perp}$,
    respectively. Solid and dashed segments denote positive and negative production,
    respectively.}
    \label{fig:dns3d_route_production}
\end{figure}

The production terms in figure~\ref{fig:dns3d_route_production} quantify the
energy extracted by each disturbance component from the instantaneous mean.
In the steady case, $P_S$ and $P_{W_\perp}$ are positive and already appreciable
at $\hat{t}=0$, and both increase during the breakdown interval. In contrast,
$P_{W_0}$ remains considerably smaller and predominantly negative, indicating
a weak return of energy from the two-dimensional wave to the mean. At the
beginning of breakdown in the pulsatile cases, $P_{W_0}$ is positive and dominates
production, consistent with the large energy of the amplified primary TS wave
in \S\ref{sec:3d}. Its magnitude increases substantially with
$A_b$. Both $P_S$ and $P_{W_\perp}$ are initially several orders of
magnitude smaller but grow rapidly as the disturbance develops towards a
three-dimensional state. Later in the interval, $P_{W_0}$ decreases and becomes
negative at times, whereas $P_{W_\perp}$ remains positive and becomes the largest
production term in all pulsatile cases. Once the three-dimensional field reaches
finite amplitude, it can therefore extract substantial energy directly from the
mean shear. In figure~\ref{fig:dns3d_route_production}, pulsation strongly shifts
the early input from the mean shear towards the two-dimensional wave, while
production later in breakdown is increasingly associated with $W_\perp$.
The redistribution of this energy among disturbance components depends on the
nonlinear exchanges between them.

% figure 12
\begin{figure}
    \centering
    \includegraphics{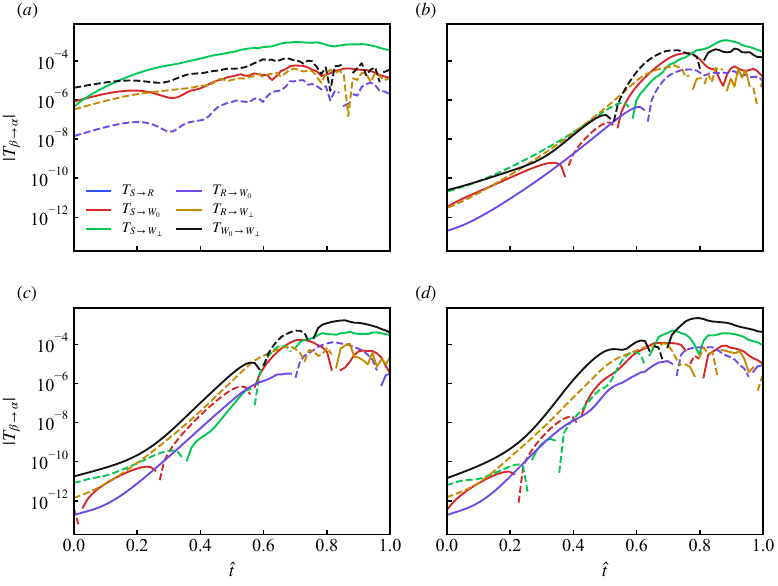}
    \caption{Nonlinear energy-transfer rates during the breakdown interval for $(a)$ steady
    flow and $(b-d)$ $A_b=0.08$, $0.20$ and $0.30$, respectively. Shown are the
    magnitudes of the pairwise transfers $T_{\beta\rightarrow\alpha}$, where $\beta$
    and $\alpha$ denote the donor and recipient components, respectively. Solid and
    dashed segments denote positive and negative transfer, respectively.}
    \label{fig:dns3d_nonlinear_transfers}
\end{figure}

The nonlinear transfer rates among the four disturbance components are given in
figure~\ref{fig:dns3d_nonlinear_transfers}. In the steady case,
$T_{S\rightarrow W_\perp}$ is positive and is the strongest exchange over most
of the breakdown interval. The streak thus provides the principal nonlinear
input to the three-dimensional wave field, consistent with its substantial
energy and the pronounced streamwise organisation in
figures~\ref{fig:dns3d_energy_partition} and
\ref{fig:dns3d_structure_evolution}. The weaker exchange between $W_0$ and
$W_\perp$ has the opposite direction. The predominantly negative
$T_{W_0\rightarrow W_\perp}$ corresponds to a transfer from the three-dimensional
wave field back to the two-dimensional wave. This return of energy is
qualitatively consistent with the intermodal energy
redistribution reported by \citet{saikiSpatialSimulationSecondary1993} during
secondary instability in steady channel flow. The remaining exchanges,
including those involving the roll component, are generally smaller.

At $A_b=0.08$, the transfers retain important features of the organisation in
steady flow, but the two-dimensional wave is substantially more active. Transfers
from the streak to both $W_0$ and $W_\perp$ increase rapidly as breakdown
proceeds, while the exchange between $W_0$ and $W_\perp$ becomes comparable in
magnitude over part of the interval. However, $T_{W_0\rightarrow W_\perp}$ is
initially negative, corresponding to $W_\perp\rightarrow W_0$, and subsequently
becomes positive. Its large instantaneous magnitude need not therefore yield
a comparably large net transfer over the full interval. This behaviour is
consistent with the intermediate character of the $A_b=0.08$ case in
\S\ref{sec:3d}, where a substantial streak component develops while the
two-dimensional wave remains dynamically important.

For $A_b=0.20$ and $0.30$,
$T_{W_0\rightarrow W_\perp}$ becomes predominantly positive and grows rapidly
through the middle and latter parts of breakdown. Its magnitude eventually exceeds that of
$T_{S\rightarrow W_\perp}$, indicating an increasingly strong nonlinear
transfer directly from the spanwise-uniform wave field to the fully
three-dimensional modes. Transfer from the streak to $W_\perp$ remains
appreciable but becomes relatively less prominent as $A_b$ increases. The
exchange between $W_0$ and $W_\perp$ thus changes direction as well as magnitude.
Energy is transferred predominantly from the three-dimensional field back to the
two-dimensional wave in steady flow, whereas stronger pulsation produces a
substantial transfer in the reverse direction. Transfers involving the roll
remain comparatively weak throughout, despite the role of the roll velocity in
the production of streak energy from the mean shear.

% figure 13
\begin{figure}
    \centering
    \includegraphics{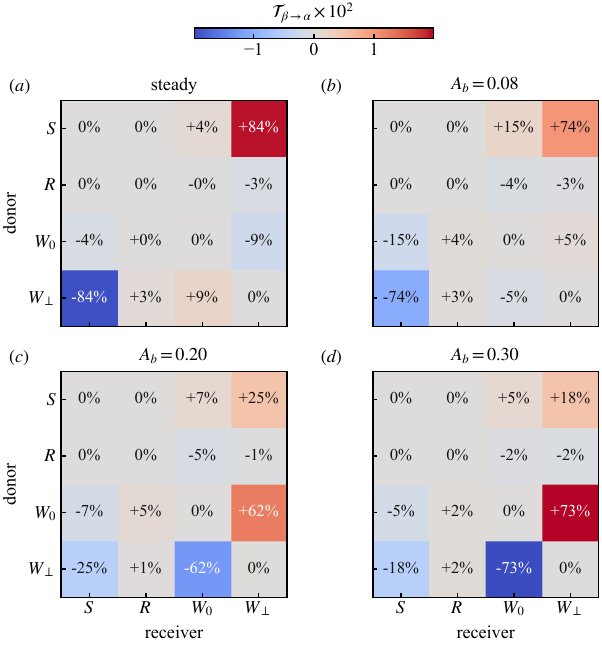}
    \caption{Nonlinear energy transfer among the streak, roll, two-dimensional wave and
three-dimensional wave components for $(a)$ steady flow and $(b-d)$ $A_b=0.08$,
$0.20$ and $0.30$, respectively. Rows denote donor components and columns denote
recipient components. Positive values indicate transfer from the row component to the
column component. The annotated percentages indicate the relative contribution of each
pairwise exchange to the total intercomponent transfer.}
    \label{fig:dns3d_transfer_matrix}
\end{figure}

Several instantaneous transfers fluctuate strongly and reverse direction during
breakdown. We quantify their net contributions by integrating over the complete
breakdown interval,
\begin{equation}
    \mathcal{T}_{\beta\rightarrow\alpha}
    =
    \int_{t_1}^{t_2}
    T_{\beta\rightarrow\alpha}(t)\,\mathrm{d}t .
\end{equation}
The integrated exchanges are arranged by donor and recipient in
figure~\ref{fig:dns3d_transfer_matrix}. In the steady case, the dominant nonlinear transfer is
from the streak to the three-dimensional wave, accounting for approximately
$84\%$ of the total intercomponent exchange. The $W_0$--$W_\perp$ interaction
has the opposite net direction, with a transfer from $W_\perp$ back to $W_0$,
consistent with the instantaneous histories and the intermodal return of energy
reported by
\citet{saikiSpatialSimulationSecondary1993}. At $A_b=0.08$, the streak remains
the principal donor to $W_\perp$, contributing approximately $74\%$, while the
net $W_0\rightarrow W_\perp$ transfer is small and positive. The balance changes
markedly at larger pulsation amplitudes. For $A_b=0.20$,
$W_0\rightarrow W_\perp$ accounts for approximately $62\%$ of the integrated
exchange, compared with $25\%$ from $S\rightarrow W_\perp$, and at
$A_b=0.30$ these contributions become approximately $73\%$ and $18\%$,
respectively. Transfers involving the roll remain comparatively weak in all
cases. The dominant nonlinear input to $W_\perp$ is thus supplied by the streak
in steady and weakly pulsatile flow, and by the two-dimensional wave at larger
$A_b$.

% figure 14
\begin{figure}
    \centering
    \includegraphics{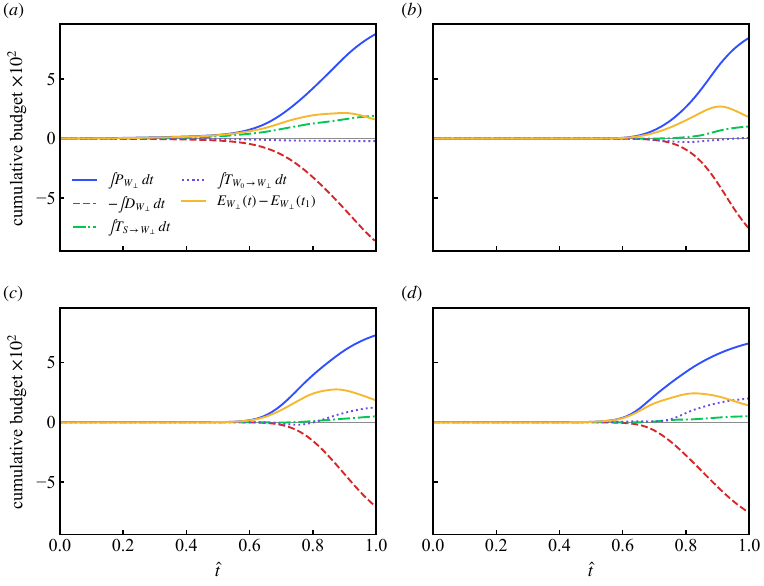}
    \caption{Cumulative energy budget of the three-dimensional wave component $W_\perp$
during the breakdown interval for $(a)$ steady flow and $(b-d)$ $A_b=0.08$, $0.20$
and $0.30$, respectively. The cumulative production, dissipation and nonlinear
transfers from the streak and two-dimensional wave components are compared with
$E_{W_\perp}(t)-E_{W_\perp}(t_1)$.}
    \label{fig:dns3d_cumulative_budget}
\end{figure}
The full energy balance of the three-dimensional wave field follows by
integrating the $W_\perp$ energy equation from the beginning of the breakdown
interval to an arbitrary time $t$,
\begin{equation}
    E_{W_\perp}(t)-E_{W_\perp}(t_1)
    =
    \int_{t_1}^{t}
    \left(
        P_{W_\perp}
        -D_{W_\perp}
        +T_{S\rightarrow W_\perp}
        +T_{R\rightarrow W_\perp}
        +T_{W_0\rightarrow W_\perp}
    \right)\,\mathrm{d}t .
\end{equation}
The principal cumulative contributions to this balance are plotted in
figure~\ref{fig:dns3d_cumulative_budget}. The transfer $T_{R\rightarrow W_\perp}$
is omitted because it remains comparatively small, as seen in
figures~\ref{fig:dns3d_nonlinear_transfers} and
\ref{fig:dns3d_transfer_matrix}. In all four cases, production from the
instantaneous mean and viscous dissipation are the largest terms and largely
oppose one another. The growth of $W_\perp$ therefore draws on both nonlinear
transfer from the other disturbance components and direct production. Once the
three-dimensional field has developed sufficient amplitude, it extracts
substantial energy directly from the mean shear, while a comparable fraction is
removed by viscous dissipation.

The nonlinear contributions distinguish the pathways through which $W_\perp$
develops. In steady flow, the cumulative $S\rightarrow W_\perp$ transfer makes
a positive contribution, whereas the cumulative
$W_0\rightarrow W_\perp$ transfer is slightly negative, consistent with the
return of energy to the two-dimensional wave in
figures~\ref{fig:dns3d_nonlinear_transfers} and
\ref{fig:dns3d_transfer_matrix}. At $A_b=0.08$, the streak contribution remains
positive and appreciable, while the net contribution from $W_0$ is small because
the instantaneous exchange changes direction during breakdown. For
$A_b=0.20$ and $0.30$, by contrast, the cumulative
$W_0\rightarrow W_\perp$ transfer becomes positive and exceeds the corresponding
streak contribution, providing an increasingly important part of the net growth
of the three-dimensional field. Although direct production and dissipation
dominate the $W_\perp$ budget in every case, the nonlinear input shifts
systematically from the streak towards the two-dimensional wave as the pulsation
amplitude increases.
% figure 15
\begin{figure}
    \centering
    \includegraphics{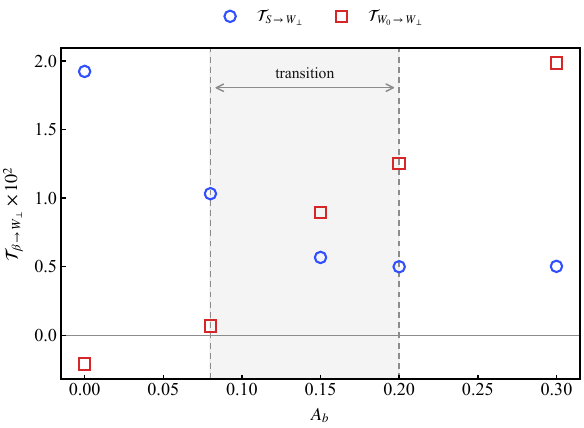}
    \caption{Integrated nonlinear transfers to the three-dimensional wave component from
the streak and two-dimensional wave components,
$\mathcal{T}_{S\rightarrow W_\perp}$ and
$\mathcal{T}_{W_0\rightarrow W_\perp}$, as functions of pulsation amplitude $A_b$.
The shaded region indicates the range over which the ordering of the two transfer
pathways changes among the sampled cases.}
    \label{fig:dns3d_route_crossover}
\end{figure}

The two dominant nonlinear inputs in figure~\ref{fig:dns3d_route_crossover}
illustrate how the energy supplied to $W_\perp$ varies with pulsation amplitude.
An additional case at $A_b=0.15$ was computed to better resolve the change in
their relative importance. The integrated $S\rightarrow W_\perp$ transfer decreases
with increasing $A_b$, whereas the $W_0\rightarrow W_\perp$ contribution
increases and becomes larger by $A_b=0.15$. This additional case strengthens the
evidence for a crossover from nonlinear transfer supplied mainly by the streak
to transfer supplied mainly by the two-dimensional wave. With the limited number
of sampled amplitudes, we do not attempt to identify a unique crossover value.
The shaded region indicates only the range over which this reorganisation occurs.

\FloatBarrier
\section{Conclusions}\label{sec:conclusion}
In the present study, we investigated the breakdown of Tollmien--Schlichting waves
in pulsatile channel flow and compared it with the corresponding steady transition.
Floquet analysis shows that increasing pulsation produces very large intracyclic
amplification of the primary TS wave while only weakly changing its preferred
streamwise wavelength. The two-dimensional DNS confirm the cruising and ballistic
nonlinear regimes reported by \citet{pierLinearNonlinearDynamics2017}. We extend
this picture through the disturbance-energy budget. In the cruising regime, the small,
rapid oscillations superposed on the slowly varying wave energy are associated with
repeated sign changes in production, caused primarily by rapid variations in the
correlation between the streamwise and wall-normal disturbance velocities. In the
ballistic regime, the energy exchange is concentrated within a shorter part of the
cycle, with strong positive production during amplification followed by negative
production that contributes to the subsequent decay.

The three-dimensional simulations show that pulsation changes the organisation of
transition rather than simply advancing its onset. In steady flow, a strong
streamwise-invariant response develops before rapid breakdown, accompanied by
substantial streak energy and elongated streamwise vortical structures. The weakly
pulsatile case at $A_b=0.08$ retains part of this intermediate organisation. At
larger pulsation amplitudes, the two-dimensional wave remains prominent over a
larger fraction of the breakdown interval, while the streak component and the
associated streamwise organisation become much less pronounced. Breakdown then
proceeds more directly from the amplified TS-wave structure towards fully
three-dimensional motion. Despite these differences, the duration of rapid
breakdown remains comparable among the cases considered, and the three-dimensional
component ultimately dominates the Reynolds shear stress and momentum transport.

The energy analysis identifies the corresponding change in nonlinear pathway. In
the steady case, the dominant nonlinear input to the three-dimensional field is
supplied by the streak, while the exchange between the two- and three-dimensional
wave components includes a net return of energy towards the two-dimensional wave,
consistent with the intermodal redistribution reported for classical secondary
instability. At $A_b=0.08$, the streak remains the principal nonlinear donor,
although the two-dimensional wave becomes more active. For $A_b=0.20$ and $0.30$,
this balance is reversed and the transfer from the two-dimensional wave to the
three-dimensional field becomes dominant. The additional case at $A_b=0.15$
further supports a transition between these two organisations, although the
available amplitudes do not determine a unique crossover value. Once the
three-dimensional field has developed, direct production from the instantaneous
mean shear becomes large in all cases and is substantially balanced by viscous
dissipation. Pulsation therefore reorganises the nonlinear route by which the
primary TS wave develops into broadband three-dimensional motion, from a route
dominated by streak-mediated transfer in steady and weakly pulsatile flow towards
one dominated by direct transfer from the amplified two-dimensional wave at
stronger pulsation.

\paragraph*{Acknowledgment.} We are very grateful to the anonymous reviewers.

\paragraph*{Funding.} This research was funded by the National Natural Science Foundation
of China through grant numbers 12672322, 12302326 and U2341281.

\paragraph*{Declaration of interests.} The authors report no conflict of interest.

\appendix
\section{Temporal convergence of the Floquet analysis}\label{app:temporal}
Temporal convergence of the Floquet calculation is assessed by varying the number of
time steps per pulsation period, $N_t$, while retaining the same spatial discretisation.
The linear disturbance equations are advanced over one period using the
Crank--Nicolson scheme with $\Delta t=T/N_t$, and the dominant Floquet multiplier is
used to determine the growth rate $\omega_i=\ln|\mu|/T$.
Table~\ref{tab:Nt_convergence} compares the computed growth rate with the benchmark
value reported by \citet{pierLinearNonlinearDynamics2017}. The result converges
systematically towards the reference value as $N_t$ is increased, with the absolute
error decreasing consistently with the second-order temporal accuracy of the
Crank--Nicolson scheme. At $N_t=5\times10^4$, the difference is
$1.12\times10^{-9}$. As an independent check, the monodromy operator was also supplied
in matrix-free form to the ARPACK-based \texttt{eigs} routine, which returned an
indistinguishable dominant growth rate. Together with the neutral-boundary comparison
in figure~2(a), these results validate the Floquet calculation used to initialise the
primary TS disturbance.
% table 3
\begin{table}[htbp]
    \centering
    \renewcommand{\arraystretch}{1.15}
    \begin{tabular}{c c c c c c}
        $N_t$ & $\omega_i$ & Absolute error & $N_t$ & $\omega_i$ & Absolute error \\
        \midrule
        $1\times 10^3$ &  0.00472209 &  $3.37\times 10^{-6}$ & $1\times 10^4$ & 0.00472543 & $3.21\times 10^{-8}$\\
        $2\times 10^3$ &  0.00472462 &  $8.36\times 10^{-7}$ & $2\times 10^4$ & 0.00472545 & $7.02\times 10^{-9}$ \\
        $5\times 10^3$ &  0.00472532 &  $1.32\times 10^{-7}$ & $5\times 10^4$ & 0.00472546 & $1.12\times 10^{-9}$ \\
         &   &  & Ref. & 0.00472546 & N/A\\
    \end{tabular}
    \caption{Temporal convergence of the leading Floquet growth rate $\omega_i$ with the
number of time steps per pulsation period, $N_t$. The absolute error is evaluated
relative to the benchmark value reported by
\citet{pierLinearNonlinearDynamics2017}.}
    \label{tab:Nt_convergence}
\end{table}

\FloatBarrier
\bibliographystyle{plainnat}
\bibliography{references}

@article{andrianoAsymptoticAnalysisPulsating2024,
  title = {On the Asymptotic Analysis of Pulsating Planar {{Poiseuille}} Flow Instabilities},
  author = {Andriano, G. and Passaggia, P. -Y. and Caillol, C. and Higelin, P. and Harambat, F. and Houille, S.},
  year = 2024,
  month = oct,
  journal = {Proc. R. Soc. A.},
  volume = {480},
  number = {2300},
  pages = {20240256},
  issn = {1364-5021, 1471-2946},
  doi = {10.1098/rspa.2024.0256},
  urldate = {2025-06-08},
  langid = {english}
}

@article{avilaTransitionTurbulencePipe,
  title = {Transition to {{Turbulence}} in {{Pipe Flow}}},
  author = {Avila, Marc and Barkley, Dwight and Hof, Bj{\"o}rn},
  year = 2023,
  journal = {Annual Review of Fluid Mechanics},
  volume = {55},
  pages = {575--602},
  publisher = {Annual Reviews},
  langid = {english}
}

@article{biauTransientGrowthPerturbations2016,
  title = {Transient Growth of Perturbations in {{Stokes}} Oscillatory Flows},
  author = {Biau, Damien},
  year = 2016,
  month = may,
  journal = {J. Fluid Mech.},
  volume = {794},
  publisher = {Cambridge University Press (CUP)},
  issn = {0022-1120, 1469-7645},
  doi = {10.1017/jfm.2016.210},
  urldate = {2025-07-14},
  copyright = {https://www.cambridge.org/core/terms},
  langid = {english}
}

@article{burnsDedalusFlexibleFramework2020,
  title = {Dedalus: {{A}} Flexible Framework for Numerical Simulations with Spectral Methods},
  shorttitle = {Dedalus},
  author = {Burns, Keaton J. and Vasil, Geoffrey M. and Oishi, Jeffrey S. and Lecoanet, Daniel and Brown, Benjamin P.},
  year = 2020,
  month = apr,
  journal = {Phys. Rev. Research},
  volume = {2},
  number = {2},
  pages = {023068},
  issn = {2643-1564},
  doi = {10.1103/PhysRevResearch.2.023068},
  urldate = {2025-05-13},
  langid = {english}
}

@article{groschStabilitySteadyTimedependent1968,
  title = {The Stability of Steady and Time-Dependent Plane {{Poiseuille}} Flow},
  author = {Grosch, Chester E. and Salwen, Harold},
  year = 1968,
  month = oct,
  journal = {J. Fluid Mech.},
  volume = {34},
  number = {1},
  pages = {177--205},
  issn = {0022-1120, 1469-7645},
  doi = {10.1017/S0022112068001837},
  urldate = {2025-11-18},
  copyright = {https://www.cambridge.org/core/terms},
  langid = {english}
}

@article{hamiltonRegenerationMechanismsNearwall1995,
  title = {Regeneration Mechanisms of Near-Wall Turbulence Structures},
  author = {Hamilton, James M. and Kim, John and Waleffe, Fabian},
  year = 1995,
  month = mar,
  journal = {J. Fluid Mech.},
  volume = {287},
  pages = {317--348},
  issn = {0022-1120, 1469-7645},
  doi = {10.1017/S0022112095000978},
  urldate = {2026-08-26},
  copyright = {https://www.cambridge.org/core/terms},
  langid = {english}
}

@article{herbertSecondaryInstabilityBoundary1988,
  title = {Secondary {{Instability}} of {{Boundary Layers}}},
  author = {Herbert, T},
  year = 1988,
  journal = {Annual Review of Fluid Mechanics},
  volume = {20},
  publisher = {Annual Reviews},
  langid = {english}
}

@article{kernSubharmonicEigenvalueOrbits2022,
  title = {Subharmonic Eigenvalue Orbits in the Spectrum of Pulsating {{Poiseuille}} Flow},
  author = {Kern, J.S. and Hanifi, A. and Henningson, D.S.},
  year = 2022,
  month = aug,
  journal = {J. Fluid Mech.},
  volume = {945},
  pages = {A11},
  issn = {0022-1120, 1469-7645},
  doi = {10.1017/jfm.2022.515},
  urldate = {2025-05-09},
  langid = {english}
}

@article{kernTransientLinearStability2021,
  title = {Transient Linear Stability of Pulsating {{Poiseuille}} Flow Using Optimally Time-Dependent Modes},
  author = {Kern, J.S. and Beneitez, M. and Hanifi, A. and Henningson, D.S.},
  year = 2021,
  month = nov,
  journal = {J. Fluid Mech.},
  volume = {927},
  pages = {A6},
  issn = {0022-1120, 1469-7645},
  doi = {10.1017/jfm.2021.743},
  urldate = {2025-03-27},
  langid = {english}
}

@article{klebanoffThreedimensionalNatureBoundarylayer1962,
  title = {The Three-Dimensional Nature of Boundary-Layer Instability},
  author = {Klebanoff, P. S. and Tidstrom, K. D. and Sargent, L. M.},
  year = 1962,
  month = jan,
  journal = {J. Fluid Mech.},
  volume = {12},
  number = {1},
  pages = {1--34},
  issn = {0022-1120, 1469-7645},
  doi = {10.1017/S0022112062000014},
  urldate = {2026-08-25},
  copyright = {https://www.cambridge.org/core/terms},
  langid = {english}
}

@article{kleiserNumericalSimulationTransition1991,
  title = {Numerical {{Simulation}} of {{Transition}} in {{Wall-Bounded Shear Flows}}},
  author = {Kleiser, L and Zang, Thomas},
  year = 1991,
  journal = {Annual Review of Fluid Mechanics},
  volume = {23},
  pages = {495--537},
  publisher = {Annual Reviews},
  langid = {english}
}

@article{kozlovDevelopmentFiniteamplitudeDisturbances1984,
  title = {Development of Finite-Amplitude Disturbances in {{Poiseuille}} Flow},
  author = {Kozlov, V. V. and Ramazanov, M. P.},
  year = 1984,
  month = oct,
  journal = {J. Fluid Mech.},
  volume = {147},
  pages = {149--157},
  issn = {0022-1120, 1469-7645},
  doi = {10.1017/S0022112084002020},
  urldate = {2026-08-26},
  copyright = {https://www.cambridge.org/core/terms},
  langid = {english}
}

@article{kuBloodFlowArteries1997,
  title = {Blood Flow in Arteries},
  author = {Ku, David N},
  year = 1997,
  journal = {Annual Review of Fluid Mechanics},
  volume = {29},
  pages = {399--434},
  langid = {english}
}

@article{leeSimulationsNaturalTransition2017,
  title = {Simulations of Natural Transition in Viscoelastic Channel Flow},
  author = {Lee, Sang Jin and Zaki, Tamer A.},
  year = 2017,
  month = jun,
  journal = {J. Fluid Mech.},
  volume = {820},
  pages = {232--262},
  issn = {0022-1120, 1469-7645},
  doi = {10.1017/jfm.2017.198},
  urldate = {2025-12-16},
  copyright = {https://www.cambridge.org/core/terms},
  langid = {english}
}

@article{lozano-duranCauseandeffectLinearMechanisms2021,
  title = {Cause-and-Effect of Linear Mechanisms Sustaining Wall Turbulence},
  author = {{Lozano-Dur{\'a}n}, Adri{\'a}n and Constantinou, Navid C. and Nikolaidis, Marios-Andreas and Karp, Michael},
  year = 2021,
  month = may,
  journal = {J. Fluid Mech.},
  volume = {914},
  pages = {A8},
  issn = {0022-1120, 1469-7645},
  doi = {10.1017/jfm.2020.902},
  urldate = {2026-08-26},
  langid = {english}
}

@article{orszagSecondaryInstabilityWallbounded1983,
  title = {Secondary Instability of Wall-Bounded Shear Flows},
  author = {Orszag, Steven A. and Patera, Anthony T.},
  year = 1983,
  month = mar,
  journal = {J. Fluid Mech.},
  volume = {128},
  pages = {347--385},
  issn = {0022-1120, 1469-7645},
  doi = {10.1017/S0022112083000518},
  urldate = {2026-08-25},
  copyright = {https://www.cambridge.org/core/terms},
  langid = {english}
}

@article{picellaLaminarTurbulentTransition2019,
  title = {Laminar--Turbulent Transition in Channel Flow with Superhydrophobic Surfaces Modelled as a Partial Slip Wall},
  author = {Picella, Francesco and Robinet, J.-Ch. and Cherubini, S.},
  year = 2019,
  month = dec,
  journal = {J. Fluid Mech.},
  volume = {881},
  pages = {462--497},
  issn = {0022-1120, 1469-7645},
  doi = {10.1017/jfm.2019.740},
  urldate = {2026-05-16},
  langid = {english}
}

@article{pierLinearNonlinearDynamics2017,
  title = {Linear and Nonlinear Dynamics of Pulsatile Channel Flow},
  author = {Pier, Beno{\^i}t and Schmid, Peter J.},
  year = 2017,
  month = mar,
  journal = {J. Fluid Mech.},
  volume = {815},
  pages = {435--480},
  issn = {0022-1120, 1469-7645},
  doi = {10.1017/jfm.2017.58},
  urldate = {2025-03-27},
  copyright = {https://www.cambridge.org/core/terms},
  langid = {english}
}

@article{pierOptimalEnergyGrowth2021,
  title = {Optimal Energy Growth in Pulsatile Channel and Pipe Flows},
  author = {Pier, Beno{\^i}t and Schmid, Peter J.},
  year = 2021,
  month = nov,
  journal = {J. Fluid Mech.},
  volume = {926},
  pages = {A11},
  issn = {0022-1120, 1469-7645},
  doi = {10.1017/jfm.2021.702},
  urldate = {2025-06-18},
  langid = {english}
}

@article{ristDirectNumericalSimulation1995,
  title = {Direct Numerical Simulation of Controlled Transition in a Flat-Plate Boundary Layer},
  author = {Rist, U. and Fasel, H.},
  year = 1995,
  month = sep,
  journal = {J. Fluid Mech.},
  volume = {298},
  pages = {211--248},
  issn = {0022-1120, 1469-7645},
  doi = {10.1017/S0022112095003284},
  urldate = {2026-08-25},
  copyright = {https://www.cambridge.org/core/terms},
  langid = {english}
}

@article{rozhdestvenskiiInvestigationStabilityPulsating1989,
  title = {Investigation of the Stability of a Pulsating {{Poiseuille}} Flow in a Planar Channel},
  author = {Rozhdestvenskii, B.L. and Simakin, I.N. and Stoinov, M.I.},
  year = 1989,
  month = jan,
  journal = {USSR Computational Mathematics and Mathematical Physics},
  volume = {29},
  number = {1},
  pages = {65--73},
  issn = {00415553},
  doi = {10.1016/0041-5553(89)90042-6},
  urldate = {2025-06-18},
  copyright = {https://www.elsevier.com/tdm/userlicense/1.0/},
  langid = {english}
}

@article{saikiSpatialSimulationSecondary1993,
  title = {Spatial Simulation of Secondary Instability in Plane Channel Flow: Comparison of {{K}}- and {{H}}-Type Disturbances},
  shorttitle = {Spatial Simulation of Secondary Instability in Plane Channel Flow},
  author = {Saiki, E. M. and Biringen, S. and Danabasoglu, G. and Streett, C. L.},
  year = 1993,
  month = aug,
  journal = {J. Fluid Mech.},
  volume = {253},
  pages = {485--507},
  issn = {0022-1120, 1469-7645},
  doi = {10.1017/S0022112093001879},
  urldate = {2026-08-27},
  copyright = {https://www.cambridge.org/core/terms},
  langid = {english}
}

@article{sandhamLateStagesTransition1992,
  title = {The Late Stages of Transition to Turbulence in Channel Flow},
  author = {Sandham, N. D. and Kleiser, L.},
  year = 1992,
  month = dec,
  journal = {J. Fluid Mech.},
  volume = {245},
  pages = {319--348},
  issn = {0022-1120, 1469-7645},
  doi = {10.1017/S002211209200048X},
  urldate = {2026-04-28},
  copyright = {https://www.cambridge.org/core/terms},
  langid = {english}
}

@article{sandovalEdgeStatesPeriodic2025,
  title = {Edge States and the Periodic Self-Sustaining Process in the {{Stokes}} Boundary Layer},
  author = {Sandoval, Jorge and Eaves, Tom S.},
  year = 2025,
  month = nov,
  journal = {J. Fluid Mech.},
  volume = {1022},
  pages = {A10},
  issn = {0022-1120, 1469-7645},
  doi = {10.1017/jfm.2025.10725},
  urldate = {2026-08-21},
  langid = {english}
}

@article{sayadiDirectNumericalSimulation2013,
  title = {Direct Numerical Simulation of Complete {{H}}-Type and {{K}}-Type Transitions with Implications for the Dynamics of Turbulent Boundary Layers},
  author = {Sayadi, Taraneh and Hamman, Curtis W. and Moin, Parviz},
  year = 2013,
  month = jun,
  journal = {J. Fluid Mech.},
  volume = {724},
  pages = {480--509},
  issn = {0022-1120, 1469-7645},
  doi = {10.1017/jfm.2013.142},
  urldate = {2026-08-24},
  copyright = {https://www.cambridge.org/core/terms},
  langid = {english}
}

@article{schmidNonmodalStabilityTheory2007,
  title = {Nonmodal {{Stability Theory}}},
  author = {Schmid, Peter J.},
  year = 2007,
  month = jan,
  journal = {Annu. Rev. Fluid Mech.},
  volume = {39},
  number = {1},
  pages = {129--162},
  issn = {0066-4189, 1545-4479},
  doi = {10.1146/annurev.fluid.38.050304.092139},
  urldate = {2025-11-29},
  langid = {english}
}

@book{schmidStabilityTransitionShear2001,
  title = {Stability and Transition in Shear Flows},
  author = {Schmid, Peter J. and Henningson, Dan S.},
  year = 2001,
  series = {Applied {{Mathematical Sciences}}},
  volume = {142},
  publisher = {Springer},
  address = {New York},
  isbn = {978-1-4612-6564-1 978-1-4613-0185-1},
  langid = {english}
}

@article{singerEffectsStreamwiseVortices1989,
  title = {The Effects of Streamwise Vortices on Transition in the Plane Channel},
  author = {Singer, Bart A. and Reed, Helen L. and Ferziger, Joel H.},
  year = 1989,
  month = dec,
  journal = {Physics of Fluids A: Fluid Dynamics},
  volume = {1},
  number = {12},
  pages = {1960--1971},
  issn = {0899-8213},
  doi = {10.1063/1.857521},
  urldate = {2026-08-25},
  langid = {english}
}

@article{singerNumericalSimulationsTransition1989,
  title = {Numerical Simulations of Transition in Oscillatory Plane Channel Flow},
  author = {Singer, Bart A. and Ferziger, Joel H. and Reed, Helen L.},
  year = 1989,
  month = nov,
  journal = {J. Fluid Mech.},
  volume = {208},
  pages = {45--66},
  issn = {0022-1120, 1469-7645},
  doi = {10.1017/S0022112089002764},
  urldate = {2025-06-18},
  copyright = {https://www.cambridge.org/core/terms},
  langid = {english}
}

@article{stuartNonlinearMechanicsHydrodynamic1958,
  title = {On the Non-Linear Mechanics of Hydrodynamic Stability},
  author = {Stuart, J. T.},
  year = 1958,
  month = may,
  journal = {J. Fluid Mech.},
  volume = {4},
  number = {1},
  pages = {1--21},
  issn = {0022-1120, 1469-7645},
  doi = {10.1017/S0022112058000276},
  urldate = {2026-08-25},
  copyright = {https://www.cambridge.org/core/terms},
  langid = {english}
}

@article{thomasLinearStabilityOscillatory2011,
  title = {The Linear Stability of Oscillatory {{Poiseuille}} Flow in Channels and Pipes},
  author = {Thomas, Christian and Bassom, Andrew P. and Blennerhassett, P.~J. and Davies, Christopher},
  year = 2011,
  month = sep,
  journal = {Proc. R. Soc. A.},
  volume = {467},
  number = {2133},
  pages = {2643--2662},
  issn = {1364-5021, 1471-2946},
  doi = {10.1098/rspa.2010.0468},
  urldate = {2025-06-06},
  langid = {english}
}

@article{vonkerczekInstabilityOscillatoryPlane1982,
  title = {The Instability of Oscillatory Plane {{Poiseuille}} Flow},
  author = {Von Kerczek, Christian H.},
  year = 1982,
  month = mar,
  journal = {J. Fluid Mech.},
  volume = {116},
  pages = {91--114},
  issn = {0022-1120, 1469-7645},
  doi = {10.1017/S002211208200038X},
  urldate = {2025-05-02},
  copyright = {https://www.cambridge.org/core/terms},
  langid = {english}
}

@article{womersleyMethodCalculationVelocity1955,
  title = {Method for the Calculation of Velocity, Rate of Flow and Viscous Drag in Arteries When the Pressure Gradient Is Known},
  author = {Womersley, J. R.},
  year = 1955,
  month = mar,
  journal = {The Journal of Physiology},
  volume = {127},
  number = {3},
  pages = {553--563},
  issn = {0022-3751, 1469-7793},
  doi = {10.1113/jphysiol.1955.sp005276},
  urldate = {2025-08-07},
  copyright = {http://onlinelibrary.wiley.com/termsAndConditions\#vor},
  langid = {english}
}

@article{xuNonlinearHydrodynamicInstability2020,
  title = {Nonlinear Hydrodynamic Instability and Turbulence in Pulsatile Flow},
  author = {Xu, Duo and Varshney, Atul and Ma, Xingyu and Song, Baofang and Riedl, Michael and Avila, Marc and Hof, Bj{\"o}rn},
  year = 2020,
  month = may,
  journal = {Proc. Natl. Acad. Sci. U.S.A.},
  volume = {117},
  number = {21},
  pages = {11233--11239},
  issn = {0027-8424, 1091-6490},
  doi = {10.1073/pnas.1913716117},
  urldate = {2025-06-18},
  langid = {english}
}

@article{xuNonmodalTransientGrowth2021,
  title = {Non-Modal Transient Growth of Disturbances in Pulsatile and Oscillatory Pipe Flows},
  author = {Xu, Duo and Song, Baofang and Avila, Marc},
  year = 2021,
  month = jan,
  journal = {J. Fluid Mech.},
  volume = {907},
  pages = {R5},
  issn = {0022-1120, 1469-7645},
  doi = {10.1017/jfm.2020.940},
  urldate = {2025-06-06},
  langid = {english}
}

@book{zamirPhysicsPulsatileFlow2000,
  title = {The Physics of Pulsatile Flow},
  author = {Zamir, Mair},
  year = 2000,
  publisher = {AIP Press/Springer},
  address = {New York},
  isbn = {978-0-387-98925-9},
  langid = {english}
}

@article{zangNumericalExperimentsStability1989,
  title = {Numerical Experiments on Stability and Transition in Plane Channel Flow},
  author = {Zang, Thomas A. and Krist, Steven E.},
  year = 1989,
  month = jan,
  journal = {Theoret. Comput. Fluid Dynamics},
  volume = {1},
  number = {1},
  pages = {41--64},
  issn = {0935-4964, 1432-2250},
  doi = {10.1007/BF00271421},
  urldate = {2026-08-25},
  copyright = {https://www.springer.com/tdm},
  langid = {english}
}

@article{zhangIntracyclicInstabilityStokes2025,
  title = {On the Intracyclic Instability in {{Stokes}} Layers},
  author = {Zhang, Mengqi},
  year = 2025,
  month = jun,
  journal = {J. Fluid Mech.},
  volume = {1013},
  publisher = {Cambridge University Press (CUP)},
  issn = {0022-1120, 1469-7645},
  doi = {10.1017/jfm.2025.10304},
  urldate = {2025-07-10},
  copyright = {https://creativecommons.org/licenses/by/4.0/},
  langid = {english}
}

\end{document}